\documentclass[trackchanges,twocolumn,times]{aastex701}
\usepackage{parskip}
\usepackage{natbib}
\usepackage{amsmath}
\usepackage{tipa}
\defcitealias{planck}{Planck Collaboration et~al. (2020)}

\begin{document}

\title{Lensing Anomalies from Wave Dark Matter in Galaxy Clusters}

\correspondingauthor{Rommulus Francis Lewis}

\author[orcid=0009-0004-2970-6805,sname='Lewis']{Rommulus Francis Lewis}
\affiliation{Department of Physics, University of Hong Kong, Hong Kong SAR}
\affiliation{Hong Kong Institute for Astronomy and Astrophysics, University of Hong Kong, Hong Kong SAR}
\email[show]{rommulus@connect.hku.hk}  

\author[orcid=0000-0003-1276-1248, sname='Alfred']{Amruth Alfred} 
\altaffiliation{RGC Junior Research Fellow}
\affiliation{Department of Physics, University of Hong Kong, Hong Kong SAR}
\affiliation{Hong Kong Institute for Astronomy and Astrophysics, University of Hong Kong, Hong Kong SAR}
\email{aalfred@hku.hk}

\author[0000-0003-4220-2404,sname='Lim']{Jeremy Lim}
\affiliation{Department of Physics, University of Hong Kong, Hong Kong SAR}
\affiliation{Hong Kong Institute for Astronomy and Astrophysics, University of Hong Kong, Hong Kong SAR}
\email{jjlim@hku.hk}

\begin{abstract}

\noindent Gravitational lensing has emerged as the cleanest tool to test the various particle candidates for Dark Matter (DM). All the leading candidates (whether massive or ultra-light particles) predict small-scale structure on galactic scales in the form of sub-halos around a parent halo. However, ultra-light particles also uniquely predict widespread density fluctuations with a characteristic scale throughout all halos as a result of wave interference. Here we explore, for the first time, the effects of these density fluctuations on both compact lensed knots and lensed arcs in galaxy clusters for a wide range of particle masses. Our results showcase numerous individual islands of high lensing magnification that form far away from the typical high magnification region in smooth lenses. We specifically explore the perturbations to the brightnesses and positions of the lensed images and find that these pervasive density fluctuations imprint significant changes with a strong dependence on the mass of the DM particle. As the fluctuations are random in nature, the distributions of their lensing perturbations can be used as a distinguishing feature which should be detectable in existing, ongoing and planned large-scale deep surveys with space telescopes like the Hubble, James Webb, Roman, and the Chinese Space Station Survey Telescope. Our results indicate that, with the immense influx of observations, the coming decade will provide entirely novel insights into the nature of Dark Matter.

\end{abstract}



\section{Introduction}

Unveiling the nature of Dark Matter (DM) has been at the forefront of challenges in modern physics for many decades now. The anomalously high velocities of galaxies within galaxy clusters were the original motivation \citep{zwicky}, nearly a century ago, for hypothesizing that a large amount of matter (now thought to be nearly 85\%) in our Universe may be invisible. Today, cold (i.e. slow-moving) DM is a central ingredient in the cosmological framework used to explain a host of crucial astronomical observations such as the temperature fluctuations in the cosmic microwave background  (\citetalias{planck}), the large-scale structure of our Universe, and the rotation velocities of galaxies \citep{rubin_1970}. Considering how important yet elusive DM is, large scale experimental searches have been conducted, for decades, to identify the particle responsible.

Despite these stringent searches, there is yet to be a single detection of the historically leading candidate for cold DM: the Weakly-interacting massive particle (WIMP). To add to this predicament, WIMP DM now faces astrophysical challenges on galactic and sub-galactic scales which may require complex baryonic processes as a possible resolution -- for reviews on these issues, see \cite{Weinberg_2015, Bullock_2017, sales2022baryonicsolutionschallengescosmological}. On the other hand, an up-and-coming candidate that appears to naturally leap over the challenges that WIMPs face is the ultralight axion-like particle, on the opposite end of the mass spectrum to WIMPs, spanning a mass range of $\sim 10^{-23}-10^{-20}$eV \citep{Hu_2000,Hui_2021}. These particles behave like waves (and so termed wave DM - $\psi_{\rm DM}$) with de Broglie wavelengths ($\lambda_{\rm dB}$) on astronomical scales. This wave behaviour results in novel phenomena, as demonstrated in computer simulations \citep{schive_2014, Mocz_2017, Mocz_2019, Veltmaat_2018}, such as the formation of dense cores at the center of every DM halo, and the suppression of DM halo formation below a certain size (and therefore mass). The most interesting prediction, however, is the ubiquitous density fluctuations produced as a result of wave interference. These fluctuations are powerful because they manifest as a full density modulation from zero to twice the local average mass density, along with possessing a characteristic physical size determined by $\lambda_{\rm dB}$ which only depends on two things: the mass of the particle and the mass of the DM halo (see Methods for details). Various independent observations find evidence supporting a particle mass of $\sim 10^{-22}$eV \citep{ Martino_2020, Pozo_2021, pozo_2024, pozo_2026} but studies that disagree with this mass range also exist \citep{Irsic_2016, dalal_2022}; we leave the reader to refer to excellent reviews by \cite{Hui_2021, Ferreira_2021}.\\

Among the many methods used to probe the particle nature of DM, one of the cleanest has been the phenomenon of gravitational lensing. To illustrate this with an example, one need only look at a mystery that has plagued the lensing community for nearly three decades: when one attempts to reproduce the observed flux-ratios of multiply-lensed quasars (typically four images) with models based on cold WIMP DM for the lensing galaxies, significant disagreements are typically present \citep{Mao_1998, Keeton_2005}. Today, with a much larger sample of lensed quasars, these flux-ratio anomalies (and position anomalies which are discrepancies between the predicted and observed positions of lensed images \citep{Biggs_2004,spingola_2018,Hartley_2019}) have been used to test the predictions of different DM models. Some studies show that smooth lens models motivated by WIMP DM are unable to naturally account, in many cases, for the level and prevalence of flux-ratio and position anomalies \citep{Keeton_2005, Gilman_2017, Nierenberg_2019, subversiveexternalshear}. The inclusion of WIMP DM substructure in the form of subhalos has been shown to alleviate these anomalies \citep{Laroche_2022, gong2026} in some cases, but comprehensive studies like that by \citet{xu_2015} have shown that this is not true in the majority of cases. It is crucial to note here that increasing the complexity (i.e. more free parameters via angular multipoles, external shear and baryonic structure) of the lens model has been shown to alleviate the discrepancies in some cases \citep{Hsueh_2018,cohen_2024,  Miller_Jr_2025,feng_2026} -- however, whether the strength of these additional ingredients reflect physically motivated values in accordance with observations is a subject of debate \citep{amy,subversiveexternalshear, Lewis}.\\   

Wave DM, on the other hand, has been demonstrated in an increasing number of studies to naturally provide a credible solution to lensing anomalies in galaxy lens systems owing to the pervasive density fluctuations which can significantly alter lensed image properties such as brightness and position \citep{chan,Laroche_2022,Amruth_nature,Zhou:2026wda,Palencia_2025,hou2026}, time-delays \citep{Liu_2024}, and even morphology \citep{Powell_2023}. All these studies have investigated wave DM in individual galaxies, but to date, there has been no extensive exploration of the general lensing effects of wave DM in galaxy clusters; with the exception of a recent study looking at fluctuations in extended lensed images \citep{gilman_wavedm_cluster} and a few studies that explore how wave DM and stellar microlensing mesh to explain anomalies seen in observations of lensed transients \citep{flashlights, 3mlensing, skewed_microlensing}. \\

Here, we carry out the first extensive exploration of what happens to lensed images if the DM halos of galaxy clusters were composed of wave DM. With the increasing number of large field-of-view observations with the Hubble and James Webb Space Telescope, an unprecedented number of highly-magnified giant lensed arcs in galaxy clusters are now known. Within these arcs, there are often multiply-lensed images of star-forming regions and areas of ionized hydrogen (HII regions) from the background source galaxy. These images are compact and unresolved owing to the small scale of these regions of order $\sim 1-10$ parsecs. As a parallel to lensing anomalies in galaxy lens systems, these lensed knots can also exhibit flux-ratio (and presumably position) anomalies. We will demonstrate in this work that our predictions could be used to constrain the particle nature of dark  matter in future studies by leveraging the vast datasets provided by recent surveys like VENUS (\href{https://www.stsci.edu/jwst-program-info/program/?program=6882}{GO 6882}, PI: Seiji Fujimoto) and SLICE (\href{https://www.stsci.edu/jwst-program-info/program/?program=5594}{SURVEY 5594}, PI: Guillaume Mahler, \cite{jwst_slice}) via the JWST.

\begin{figure*}[t]
    \centering
    \includegraphics[width=\linewidth]{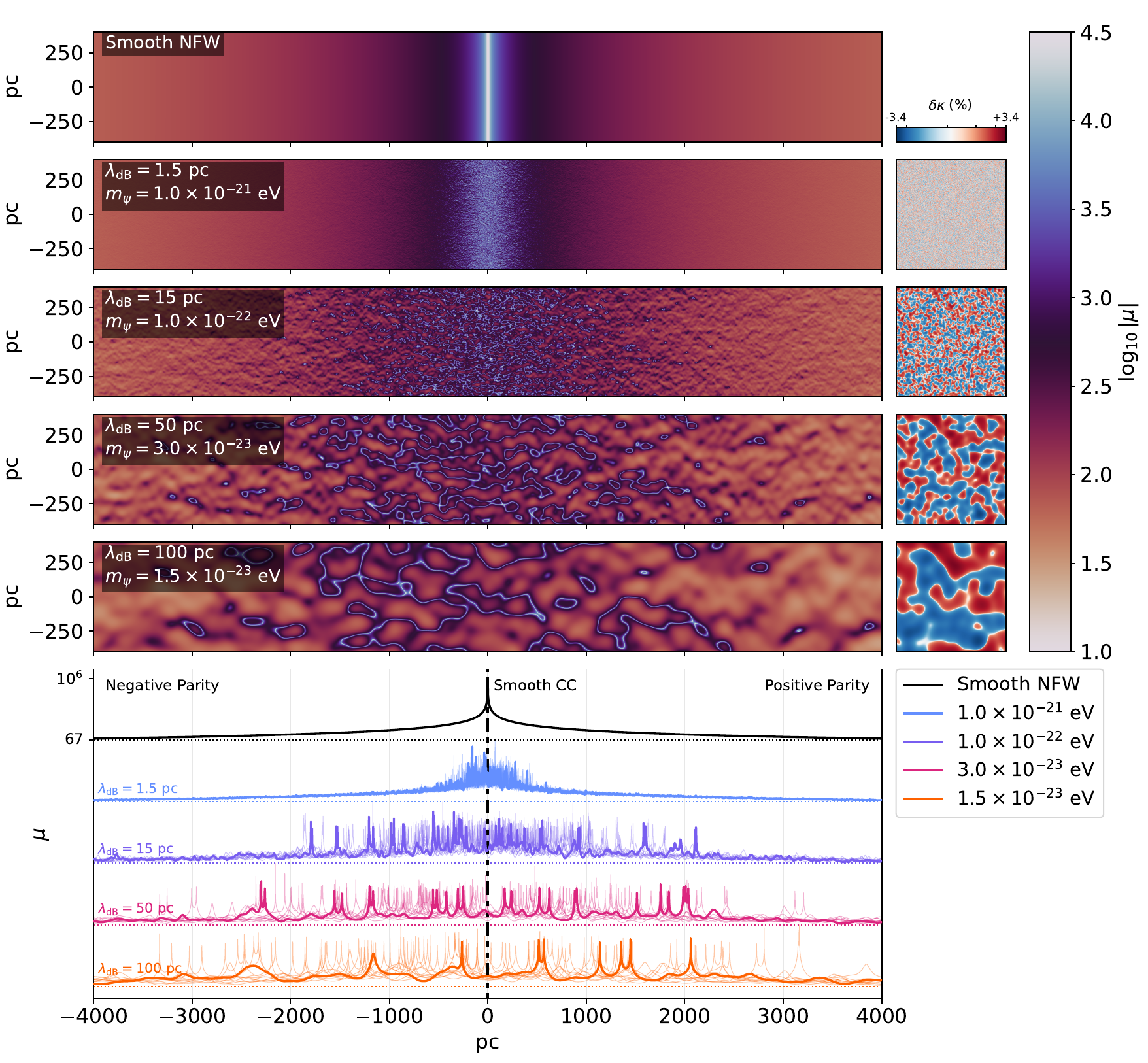}
    \caption{Critical Curve under Wave DM Density fluctuations: Panels show a zoom-in of the critical curve for a galaxy cluster mass NFW halo ($10^{15} M_{\odot}$, concentration parameter = 7, $z_{\rm lens} = 0.5$, $z_{\rm source} = 2.0$) (top panel), with successive panels showing the critical curves for wave DM comprising different $m_{\psi}$ and consequently different $\lambda_{\rm dB}$. Under wave DM, the critical curve becomes highly corrugated with the scale of the corrugation increasing with decreasing particle mass, a direct reflection of the density fluctuations. Panels to the right show the change in convergence ($\delta \kappa$) as a relative fraction of the smooth convergence with the size of the density granules following $\lambda_{\rm dB}$. Bottom panel shows the magnification as a function of distance away from the critical curve, with the thicker line showing one example trajectory and the thinner lines showing 10 random trajectories.}
    \label{fig:crit_curve_compare}
\end{figure*}



\section{Constructing wave Dark Matter Galaxy Clusters}

The de Broglie wavelength\footnote{Here and throughout the rest of the paper, $\lambda_{\rm dB}$ is the reduced de Broglie wavelength ($\lambdabar_{\rm dB} = \frac{\hbar}{mv}$), a convention adopted in wave DM literature as it represents the physical size of the density modulations instead of the distance between modulations.} ($\lambda_{\rm dB}$) of wave DM halos is given by:
\begin{equation}
\lambda_{\rm dB}=  15\left(\frac{10^{-22} \rm \, eV}{m_\psi}\right)\left(\frac{M_h}{10^{15} \, M_\odot}\right)^{-1/3} \rm pc
\label{eq:m_psi1}
\end{equation}
where $M_h$ is the total halo mass and $m_\psi$ is the particle mass \citep{schive_2014,Amruth_nature}. As reflected by this equation, as a halo becomes more massive, $\lambda_{\rm dB}$ becomes smaller for a given particle mass. For individual massive galaxies, a particle mass of $10^{-22}$eV results in $\lambda_{\rm dB}$ on the order of $\sim 100$ parsecs, while for massive galaxy clusters, $\lambda_{\rm dB}$ is on the order of $\sim 10$ parsecs. As the particle mass decreases, $\lambda_{\rm dB}$ increases proportionally as expected from wave-particle duality (where wavelength is inversely proportional to the momentum).

The density fields for wave DM halos can be constructed by combining a smooth global mass distribution (typically a Navarro-Frenk-White (NFW) profile) and a Gaussian random field (GRF) which represents the density fluctuations due to the wave interference \citep{chan,Amruth_nature}. While an approximation, this approach has been demonstrated to accurately capture the density profile of wave DM halos evolved through wave simulations in 3D \citep{Lin_2018, chan}, particularly in regions where strong gravitational lensing is relevant. This agreement is due to the large number of density fluctuations that lie along the line-of-sight which, in projection, can be represented with a Gaussian distribution using the central limit theorem in probability theory. Only one study \citep{Zhou:2026wda} so far has compared the lensing predictions between a 3D simulated halo and one constructed via the GRF method for an individual galaxy lens, finding that some differences do exist in the predicted positions of lensed images. However, in the case of galaxy clusters the density fluctuations are much more numerous as they are smaller in size relative to those found in individual galaxies (see Figure \ref{eq:m_psi1}) -- this implies that the GRF method will perform better for clusters than for individual galaxy lenses as there are many more fluctuations to be summed along the line-of-sight.

Regardless, to date no alternative exists as it is currently impossible to simulate 3D wave dark matter cluster halos due to computational complexity. We point the reader to the Appendix for details on how the GRFs are computed with the correct physical scaling \citep{Abe_wavedm,kawai_wavedm} and amplitudes \citep{Amruth_nature}. We do not include sub-halos that are predicted in both WIMP and $\psi_{\rm DM}$ so that we can explore solely the effects of the density fluctuations which are much more numerous than sub-halos; we leave it to future studies to explore the additional lensing effects of sub-halos in wave DM galaxy clusters, as has already been done for sub-halos in WIMP DM galaxy clusters \citep{Dai_2020,Williams_2024,Ji_2025,perera2026}.\\

\section{Gravitational Lensing by wave Dark Matter Galaxy Clusters}

We will now present novel predictions for the lensing effects caused by wave DM clusters for both background point sources as well as extended sources. We perform simulations for four particle masses, $m_{\psi}$ = [$1\times10^{-21}\rm eV$, $1\times10^{-22}\rm eV$, $3\times10^{-23}\rm eV$, $1.5\times10^{-23}\rm eV$], which were selected to correspond to de Broglie wavelengths of 1.5, 15, 50 and 100 parsec respectively. This range covers the typically favoured masses for $\psi_{\rm DM}$, and our simulations are run with a pixel size smaller than one-twentieth the de Broglie wavelength in all cases (except $1\times10^{-21}\rm eV$ where each pixel is $2.5$ times the de Broglie wavelength, which is still higher than the resolution found in past literature) to ensure well-resolved lensing structures.

\subsection{Magnification Maps}

Figure \ref{fig:crit_curve_compare} shows magnification maps for cluster wave DM halos ($M_h=10^{15}$) based on the four different particle masses mentioned earlier, along with a smooth NFW halo for reference. It is immediately apparent that as the de Broglie wavelength increases, the critical curve (the region of highest lensing magnification) evolves into an increasingly thicker band of critical islands that continue to form further away from the centre. The size of these critical islands also increases with the de Broglie wavelength -- as can be seen from the panels showing the projected mass of the density fluctuations, which are on the order of $\sim1\%$ relative to the underlying global smooth surface mass density.

As our simulations are of very high resolution, we encourage the reader to zoom in to view the small critical islands and patterns especially for the realisation where $\lambda_{\rm dB}$ is 1.5 parsec. We also plot curves showing the magnification as a function of distance perpendicular to the critical curve to illustrate how the fluctuations in magnification change along this direction. As the de Broglie wavelength increases, the distribution of magnifications widens with high magnification areas appearing further away from the central region, and with a closer look, one can notice that the peaks and dips in the magnification appear to have a periodic pattern linked to the de Broglie wavelength. Taking these results at face value, one can expect that lensed images forming farther away from the critical curve can be significantly perturbed in both brightness and position by wave DM halos, in stark contrast to a smooth halo which cannot produce critical islands of such high number density (even with the inclusion of sub-halos predicted in WIMP DM due to the difficulty of forming critical curves in the negative parity region as shown in \cite{Williams_2024, skewed_microlensing}).

\begin{figure*}
    \centering
    \includegraphics[width=\linewidth]{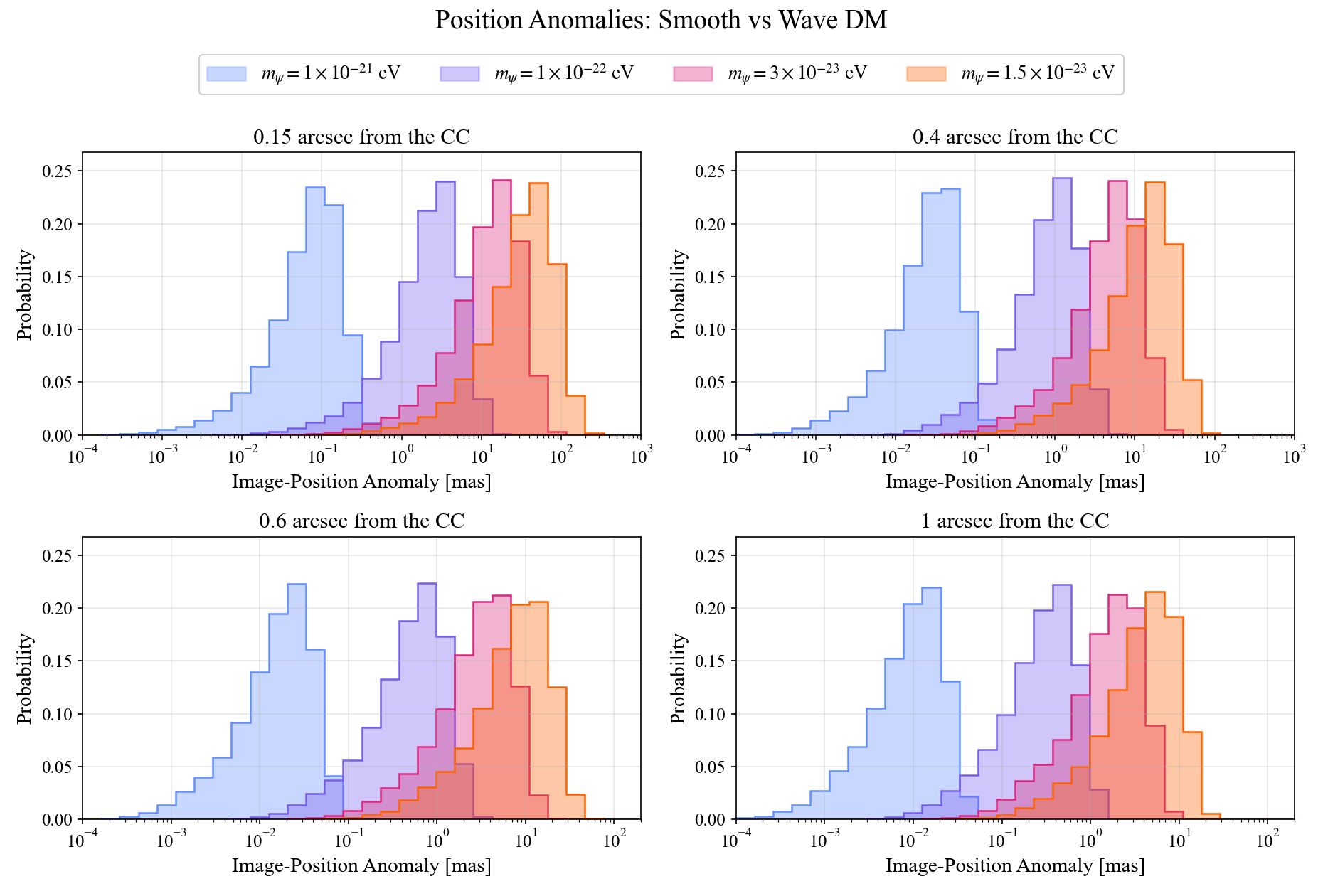}
    \caption{Position Anomalies from wave DM: Panels show the difference in positions of lensed images between the smooth and wave DM models at different distances from the critical curve (CC). With decreasing $m_{\psi}$, $\lambda_{\rm dB}$ increases and the position anomalies increase irrespective of distance from the critical curve. With increasing distance from the critical curve, the position anomalies gradually fall off for all particle masses.}
    \label{fig:position}
\end{figure*}

\begin{figure*}
    \centering
    \includegraphics[width=\linewidth]{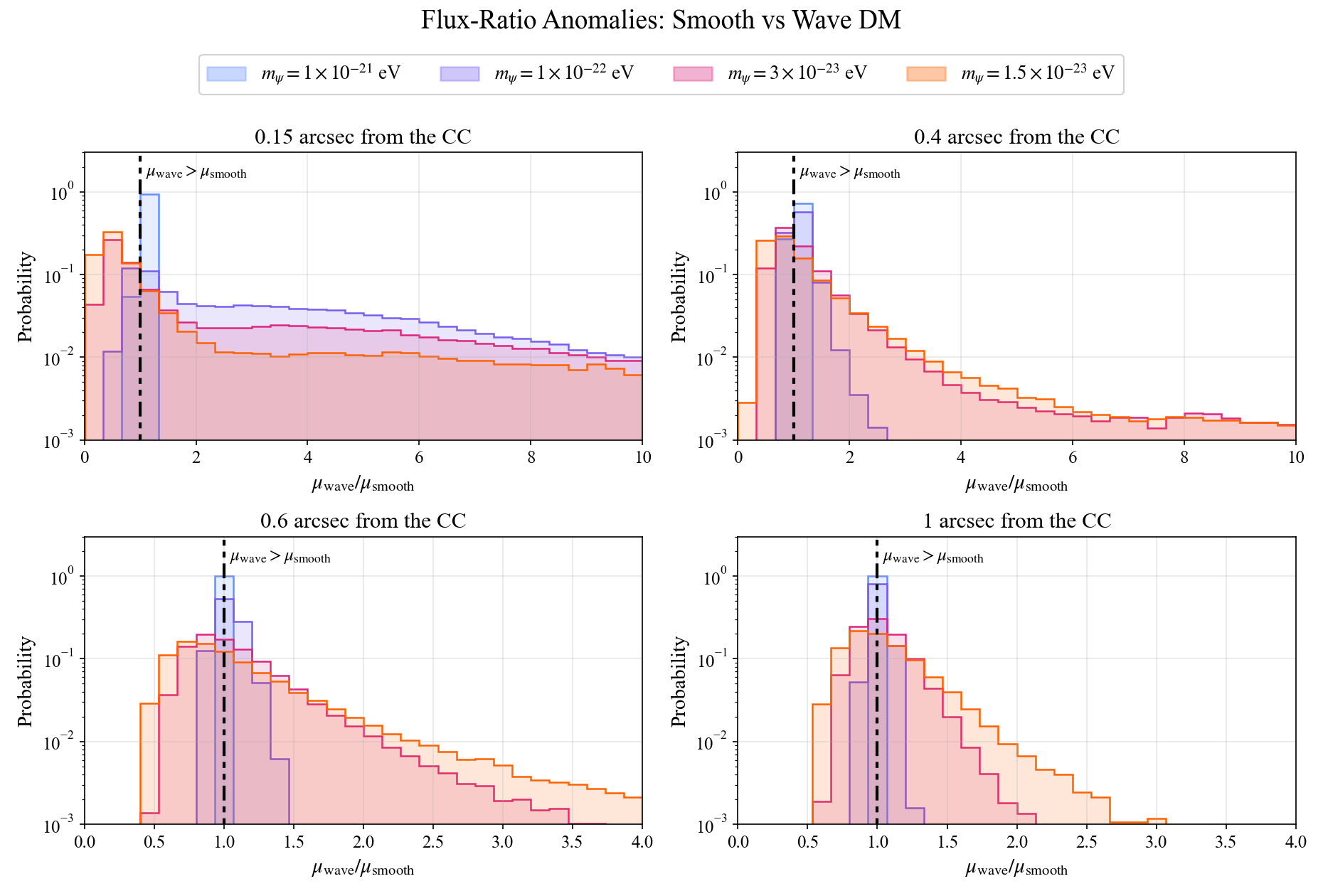}
    \caption{Flux-ratio Anomalies from wave DM: Panels show the flux-ratio anomalies represented as the ratio of magnifications in wave DM to those in the smooth model, as a function of distance from the critical curve (CC). Similar to the gradual decrease in the position anomalies, the spread in flux-ratio anomalies also decreases for all particle masses as we move further away from the critical curve.}
    \label{fig:flux_ratio}
\end{figure*}

\begin{figure*}
    \centering
\includegraphics[width=\linewidth]{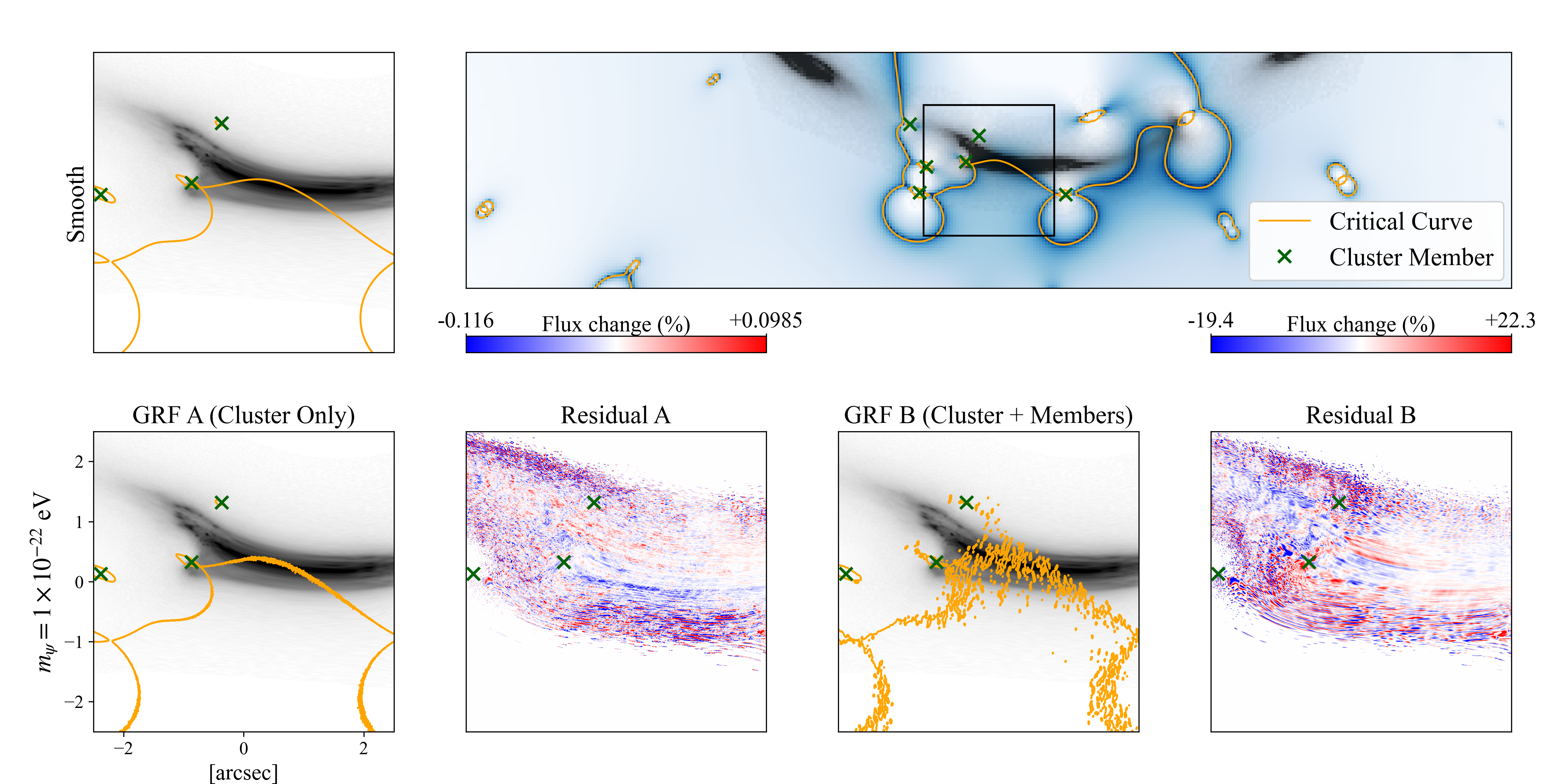}
    \caption{Effects of wave DM on lensed arcs: Panels show the flux residuals between the wave DM and the smooth model for two scenarios -- one where the density fluctuations are represented by a single GRF corresponding to the cluster halo and the second where in addition to the cluster halo each nearby cluster member halo also has its own corresponding GRF. Cluster member halo centers are indicated with green crosses.}
    \label{fig:extended}
\end{figure*}

\subsection{Position and Flux-ratio Anomalies in lensed knots}

Now we turn to the primary focus of this study: What happens to the positions and brightnesses of lensed images in galaxy clusters under the influence of wave DM density fluctuations? We investigate this question with a focus on lensed compact regions (as discussed in the Introduction) which are typically star-forming or HII regions (with typical sizes of $\sim$1-10 parsecs in the source plane). The positions of these lensed knots are usually used to constrain lens models for galaxy clusters. One unique aspect of these regions is that they are sufficiently large in size that they are not susceptible to microlensing by intracluster stars, and so any observable flux-ratio and position anomalies between lensed knot counterparts can be attributed to millilensing by compact objects. This immunity to microlensing allows them to be used to test different DM models -- as is planned for galaxy clusters using recent observations with a joint HST-JWST proposal that has obtained Paschen-$\alpha$ and [OII] emission maps (JWST Cycle 4: GO-9371 and HST Cycle 33: GO-18106, PI: Patrick Kelly).

We first divide the magnification map into square patches that are similar in size to typical lensed knots (0.008 arcseconds in the image plane assuming a source size of 5 parsecs in the source plane), and then obtain the average magnification and position shift within each patch (see Appendix for details). We then take cuts parallel to and at different distances away from the critical curve in the smooth model and compare the distribution of position and magnification differences with the same cuts taken in the $\psi_{\rm DM}$ models. 

Defining position anomalies as differences in lensed image positions predicted by $\psi_{\rm DM}$ compared with the smooth NFW, Figure \ref{fig:position} shows the distribution of position anomalies for the four different particle masses and at four different distances away from the critical curve. As intuitively expected from the patterns shown in Figure \ref{fig:crit_curve_compare}, the position anomalies increase in magnitude with increasing de Broglie wavelength and mostly range between $\sim10^{-2}-10^{2}$ milliarcseconds depending on the particle mass. These intriguing results, particularly the larger variations of $\sim 0.1$ arcseconds, suggest that it may indeed be possible to observe noticeable position anomalies in compact lensed images. This would enable the testing of wave DM and placing constraints on allowed particle masses, similar to what has been done for subhalos predicted by WIMP DM \citet{Ji_2025,perera2026}. 

Typically, galaxy cluster lens models have a global root mean square error of $\sim 0.3-0.7$ arcseconds (recent examples include \cite{jwst_slice, oguri_venus, sn_ares, sn_helios}) making the anomalies hard to detect (just as the position anomalies from WIMP subhalos are also hard to detect as shown in \cite{Williams_2024}). However, it is important to remember that the quoted RMS values for cluster lens models are averaged over the entire cluster (including regions with numerous lensed images where the model is well constrained and vast regions with no lensed images in the vicinity where the model is not well constrained) meaning the value is biased by poorly constrained regions. Thus, closer to lensed arcs with many knots, the model is better constrained and is therefore expected to have a lower RMS. Additionally, as we will show in the next section, including the effects of cluster members close to a lensed arc will inflate the expected position anomalies making them easier to detect. In a forthcoming paper (Lewis et al. in prep), we will test these predictions by making use of the large datasets available from existing and ongoing JWST observations.

In a similar fashion to the position anomalies, Figure \ref{fig:flux_ratio} shows the probability distribution of flux-ratios between the wave DM and smooth NFW halo. It is again apparent that for larger de Broglie wavelengths (i.e. lower particle masses), measurably large variations in fluxes are present even at a distance of 1 arcsecond away from the critical curve. One might notice that the flux variations for the largest $m_{\psi}$ ($1\times10^{-21}\rm eV$) are narrowly distributed around a ratio of 1. There are two explanations for this: firstly, the closest distance to the critical curve for which we evaluate the anomalies is $0.15 \arcsec$, which is far enough for this $m_{\psi}$ that the effect of the density fluctuations is significantly reduced (apparent from \autoref{fig:crit_curve_compare}). This is especially true for the largest $m_{\psi}$ as for this mass the perturbations to the magnification are confined within $\sim 0.08 \arcsec$ of the smooth critical curve. Secondly, the large source size we adopt means that the effects of the small density fluctuations average out over a sufficiently large patch. In short, increasing the de Broglie wavelength produces flux-ratio anomalies that are increasing larger in amplitude, and also more likely to persist further away from the critical curve.

To understand the underlying physical reason for why these trends in the histograms occur, we again encourage the reader to refer back to Figure \ref{fig:crit_curve_compare}. If we go a small distance away from the critical curve, there are many critical islands in wave DM which can produce significant variation in magnification whereas the magnification falls off smoothly with no abrupt fluctuations for the smooth model. These trends are sensitive to the size of the patches (which would correspond to sources of different sizes) and we have simply selected a size that is observationally motivated (see Appendix for preliminary comparisons on source size effects).

\subsection{Perturbations to Lensed Arcs}

We also make predictions on what happens to the lensed images of extended sources i.e. lensed arcs. For the first time in the literature, we also compare these very same predictions for two scenarios -- a single cluster-scale DM halo either without or with the contribution of neighbouring cluster member galaxies. This is particularly interesting in the case of wave DM since each cluster member would have its own density fluctuations with size and amplitude determined by its mass. The local perturbations will, presumably, produce differences in the lensing observables especially for parts of the lensed arcs that fall close to the members. We quantify the brightness differences between these two scenarios.

To do so, we first use synthetic images of a simulated galaxy, as shown in  Figure \ref{fig:tng} in the Appendix, from the Illustris-TNG Simulations \citep{Vogelsberger_2014, Nelson_2015} (generation described in \cite{Torrey_2015}), place this simulated galaxy inside the cluster caustic and forward lens through the galaxy cluster to obtain an elongated arc similar to the Dragon Arc. Figure \ref{fig:extended} presents our results for a selected particle of mass $1\times10^{-22}$ eV. When only a cluster-scale wave DM halo is considered, the density fluctuations do not produce large fluctuations ($\sim 0.1\%$) in the image brightness distribution. However, when nearby cluster member wave DM halos are included, the critical curve becomes significantly disturbed and produces large variations in brightness ($\sim 20\%$). Thus, these preliminary tests show that the changes in the brightnesses of extended images in galaxy clusters due to wave DM perturbations may not be detectable unless the images happen to lie close to cluster members.\\

\section{Summary}

Gravitational lensing has proven to be arguably the cleanest way to probe the particle nature of Dark Matter. Many studies have now investigated the predictions made by wave DM in the context of lensing by individual galaxies. Here, we make the first comprehensive lensing predictions for galaxy clusters incorporating the effects of wave DM. Specifically, we make predictions for the positions and brightnesses of compact lensed knots, and also predict the brightness fluctuations in extended images like lensed arcs. Our results reveal that the pervasive density fluctuations in wave DM can produce significant variations to the brightness and position of lensed images. These variations, computed relative to a smooth NFW halo, appear to be sufficiently large such that they can be detected in observations with space-based observatories like HST, JWST, CSST (to be launched) and the recently launched Roman Telescope. As these variations depend on the mass of the DM particle, they therefore function as a means to lend evidence to, or rule out, a range of particle masses.

The main caveat in these predictions is the uncertainty of the underlying smooth lens model which determines the location of the macro critical curve. However, our predictions can mitigate this uncertainty owing to their statistical power -- despite inaccuracies in the smooth lens model, the distributions of position and flux-ratio anomalies follow a characteristic scale ($\lambda_{\rm dB}$) set by the density fluctuations. This is particularly true when looking at the position and flux-ratio anomalies as a function of distance from the critical curve. These trends, with a large enough dataset, are likely to stand out even with underlying lens model uncertainties. This is increasingly becoming possible now given the large swathes of sky being surveyed with deep observations by the JWST and now the Roman Telescope. In a forthcoming paper (Lewis et al. in prep), we will test these predictions against an enormous dataset that will provide completely novel insights into the particle nature of DM and pave the path towards new physics.

\begin{acknowledgments}
The authors thank Tom Broadhurst for useful discussion and comments on the paper. R.F.L., A.A., and J.L. acknowledge support from the Research Grants Council of Hong Kong under the General Research Fund grant No. 17304425. A.A. also acknowledges support from the RGC Junior Research Fellowship. Some of the computations in this paper were performed using research computing facilities offered by Information Technology Services at the University of Hong Kong. 

The base code was written completely by hand with no AI assistance by one of the authors, the results of which have already been presented in \cite{Amruth_nature}. The code was sped-up and some plots in the paper were made with the help of Mimo V2.6 Pro. The AI generated code has been completely vetted against the original code to be bit-exact. The authors have reviewed all predictions and results and take full responsibility for the manuscript. No aspect of the writing, analysis and interpretation of the paper was assisted by AI. All writing is completely human.
\end{acknowledgments}

\begin{contribution}

R.F.L. and A.A. initiated the project and ideation, carried out simulations and calculations, and performed interpretation and analysis of results. A.A. primarily contributed to the writing. J. L. contributed to interpretation of results.

\end{contribution}

\software{Matplotlib \citep{matplotlib}, astropy \citep{astropy_1, astropy_2, astropy_3}, powerbox \citep{powerbox}, scipy \citep{scipy}}


\appendix

\section{Computing the Gaussian random fields}

The GRF for a halo radius $r_h$ is generated from a power spectrum \citep{kawai_wavedm} that follows
\begin{equation}
    P(k) = \frac{4\pi }{3r_{h}} \left(\frac{\lambda_{\rm dB}}{2}\right)^3 exp\left(\frac{-k^2 \lambda_{\rm dB}^2}{4}\right) \label{eqn:power_spec}
\end{equation}
The density fluctuations for the GRF have a radially varying standard deviation computed for a smooth NFW halo in \cite{Amruth_nature} as follows:

\begin{equation} \label{variance}
\begin{aligned}
\sigma^2_\Sigma(\boldsymbol{\xi}) &= \lambda_{\rm dB}\int_{-\infty}^{\infty} \sigma^2_\rho(z,\boldsymbol{\xi})dz \\
&\simeq \lambda_{\rm dB}\int_{-\infty}^{\infty} \rho_{\rm smooth}^2(z,\boldsymbol{\xi})dz \\
&\simeq \left\{
\begin{aligned}
&\rho^2_{\rm o} r_s \lambda_{\rm dB}\Bigg[\frac{\pi}{x}- \frac{1}{(x^2-1)^3}\Bigg[\frac{6x^4-17x^2+26}{3}+ \frac{2x^6 -7x^4 +8x^2-8}{\sqrt{1-x^2}}\mathrm{sech}^{-1}(x) \Bigg]\Bigg] , && x<1, \\[1ex]
&\rho^2_{\rm o} r_s \lambda_{\rm dB}\Bigg[\frac{\pi}{x}- \frac{1}{(x^2-1)^3}\Bigg[\frac{6x^4-17x^2+26}{3}+ \frac{2x^6 -7x^4 +8x^2-8}{\sqrt{x^2-1}}\sec^{-1}(x) \Bigg]\Bigg] , && x>1.
\end{aligned}
\right.
\end{aligned}
\end{equation}

To compute the deflection field from the wave DM density fluctuations $\alpha_{\psi_{\rm DM}}$ we simply add the deflection field from the smooth profile $\alpha_{smooth}$ with the contribution from the wave DM to obtain the contribution from both as:
\begin{equation}
    \alpha_{total}(\theta) = \sum_{i=1}^{N} \alpha_{i}(\theta) = \alpha_{smooth} + \alpha_{\psi_{\rm DM}} \label{eqn:deflection}
\end{equation}

\section{Calculating Lensing Anomalies}
In order to calculate the anomalies, rather than the computationally intensive approach of repeatedly forward lensing a source at different source positions we adopt a simpler approach. We compute the magnification map for the required configuration (the smooth NFW or with the wave DM fluctuations). We then assume a source size in the source plane ($\sim \rm 5 pc$ for the star-forming or HII regions), assume a typical magnification value ($\sim 100$) and hence obtain the size of the image in the image plane. Using this image plane size, we group up neighbouring pixels on the magnification map to make patches of the same size and then calculate the position and magnification anomalies where each patch is representative of a lensed knot. This approach is computationally lighter, less sensitive to sample statistics unlike the forward modelling approach and allows us to study the anomalies as a function of distance from the critical curve since the patches span the entire magnification map of a region close to the critical curve. 

To calculate the position anomaly for a patch, we start with the typical lensing formalism \citep{schneider} with the lens equation as:

\begin{equation}
    \beta = \theta - \alpha(\theta)
\end{equation}

where $\beta$ is the source position, $\theta$ is the image position and $\alpha$ is the deflection angle. The lensing Jacobian and its determinant can be written as:

\begin{equation}
    A = \frac{\partial {\beta}}{\partial {\theta}} = I - \frac{\partial {\alpha}}{\partial {\theta}}
\end{equation}

\begin{equation}
    \det A = (1-\alpha^s_{x,x})(1-\alpha^s_{y,y}) - \alpha^s_{x,y}\,\alpha^s_{y,x}
\end{equation}

with the magnification being related to the Jacobian as:

\begin{equation}
    \mu = \frac{1}{|\det A|}
\end{equation}

We can treat the addition of the wave DM density fluctuations as a perturbation to the smooth NFW deflection angle $\alpha_{\rm NFW + \psi_{\rm DM}} \to \alpha_{\rm NFW} + \delta \alpha_{\psi_{\rm DM}}$. Assuming the source position to be fixed ($\delta \beta = 0$), we perturb the lens equation and expand it to first order. 

\begin{equation}
    {\beta} = {\theta}+\delta{\theta} - {\alpha}({\theta}+\delta{\theta}) - \delta{\alpha}
\end{equation}
    
\begin{equation}
    \Longrightarrow A_s\,\delta\theta = \delta\alpha
\end{equation}

\begin{equation}
    \Longrightarrow \delta\theta = A_s^{-1}\,\delta\alpha
\end{equation}

Thus, we have the components of the position anomalies as:

\begin{equation}
    \delta\theta_x = \frac{(1-\alpha^s_{y,y})\,\delta\alpha_x + \alpha^s_{x,y}\,\delta\alpha_y}{\det A_s}, \qquad
\delta\theta_y = \frac{\alpha^s_{y,x}\,\delta\alpha_x + (1-\alpha^s_{x,x})\,\delta\alpha_y}{\det A_s}
\end{equation}

These equations are used to calculate the anomaly for each pixel. We then calculate the mean position anomaly vector for all pixels in a patch and use its magnitude as the position anomaly for that patch.

The calculation of the flux-ratio anomalies can be done in a much simpler way. We simply compute the magnification maps with wave DM and with only the NFW, sum the magnification values for all pixels in patch and take the ratio of the sum from the two maps as flux-anomaly for the patch. 

\section{Sensitivity of Source Size to Lensing Anomalies}
\begin{figure*}[h]
    \centering
    \includegraphics[width=0.85\linewidth]{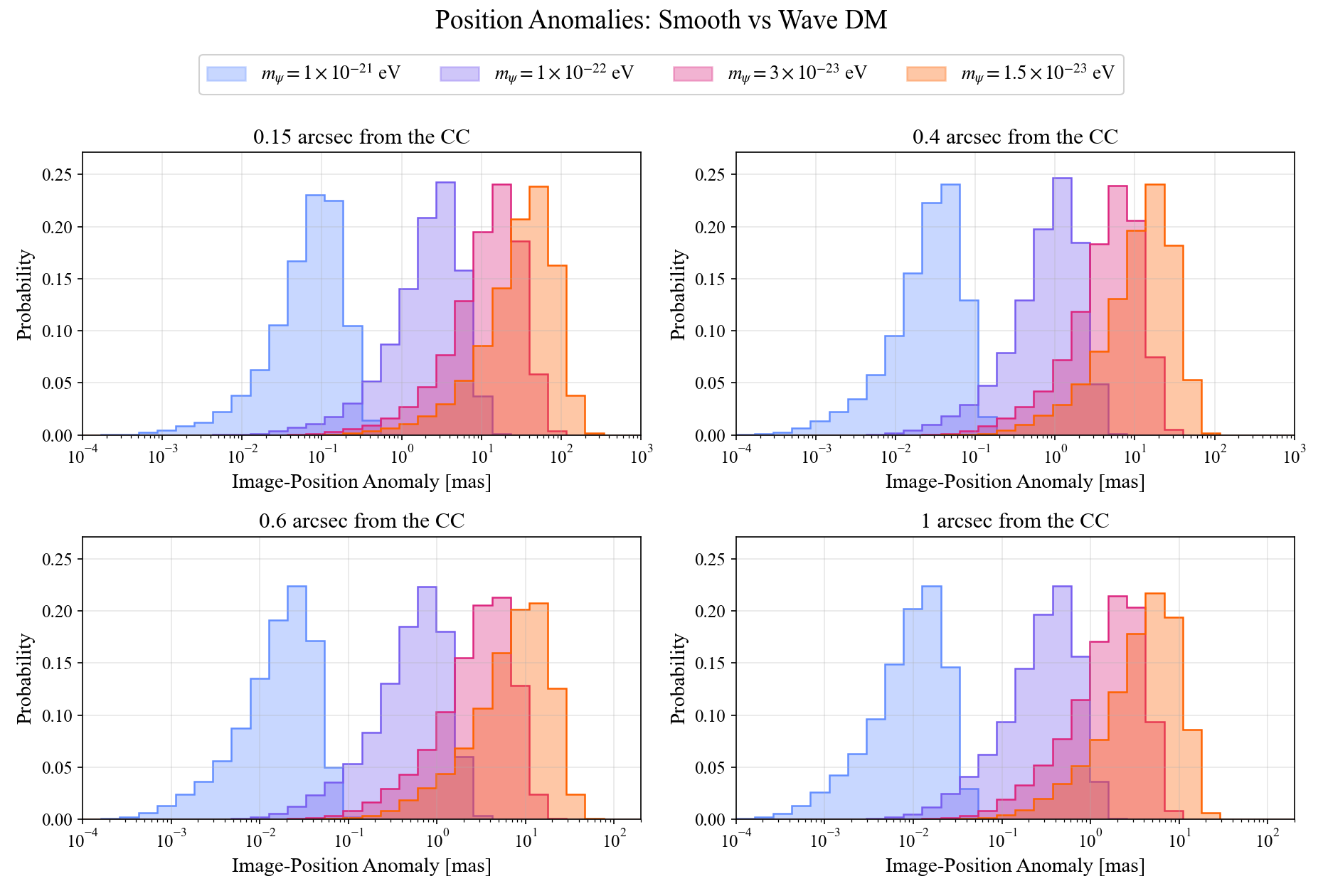}
    \caption{Position Anomalies from wave DM: Smaller source with lower magnification (Image Plane Size $\sim 0.005 \arcsec$)}
    \label{fig:position_0.005}
\end{figure*}

\begin{figure*}[h]
    \centering
    \includegraphics[width=0.85\linewidth]{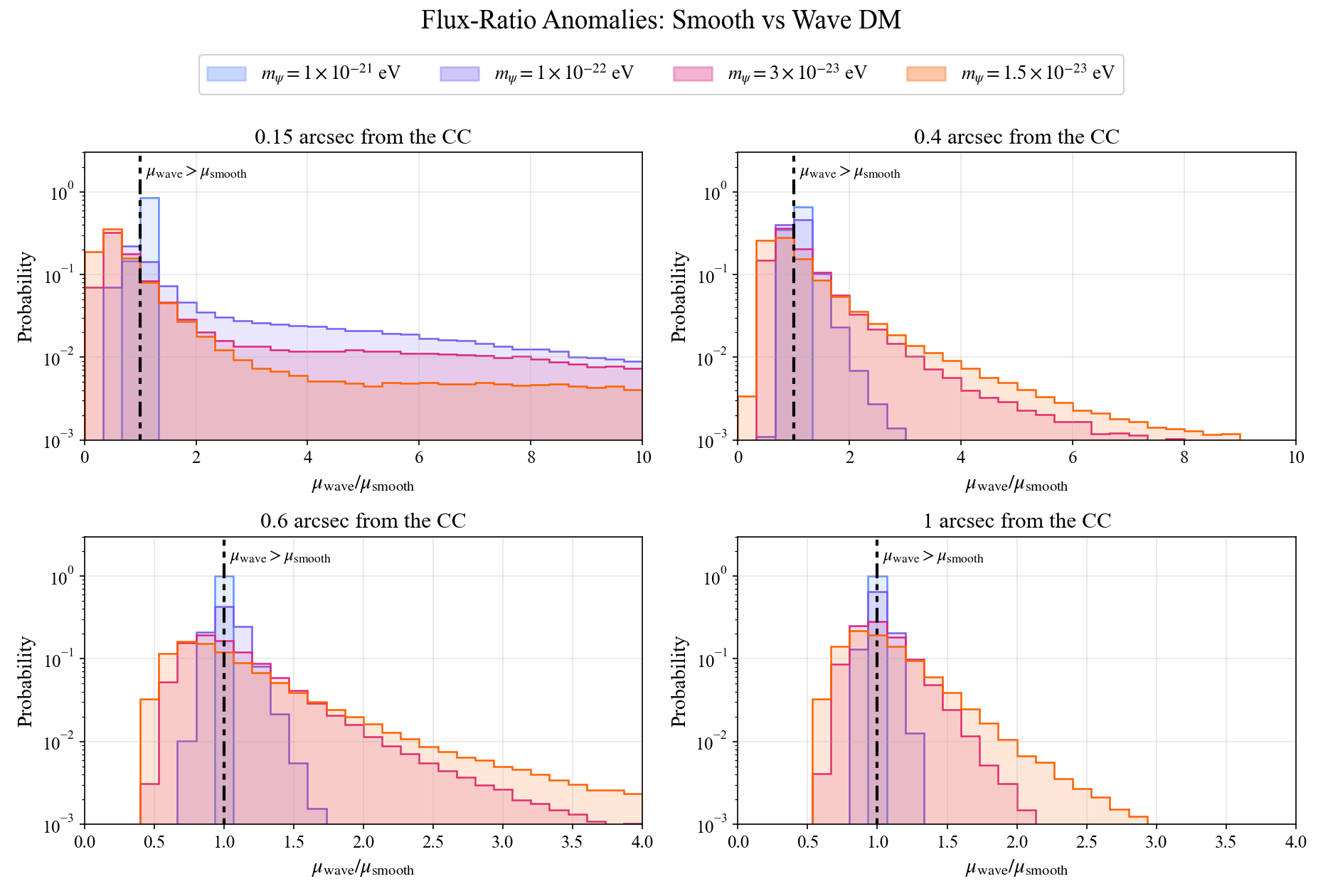}
    \caption{Flux-ratio Anomalies from wave DM: Smaller source with lower magnification (Image Plane Size $\sim 0.005 \arcsec$)}
    \label{fig:flux_ratio_0.005}
\end{figure*}

\begin{figure*}[h]
    \centering
    \includegraphics[width=0.85\linewidth]{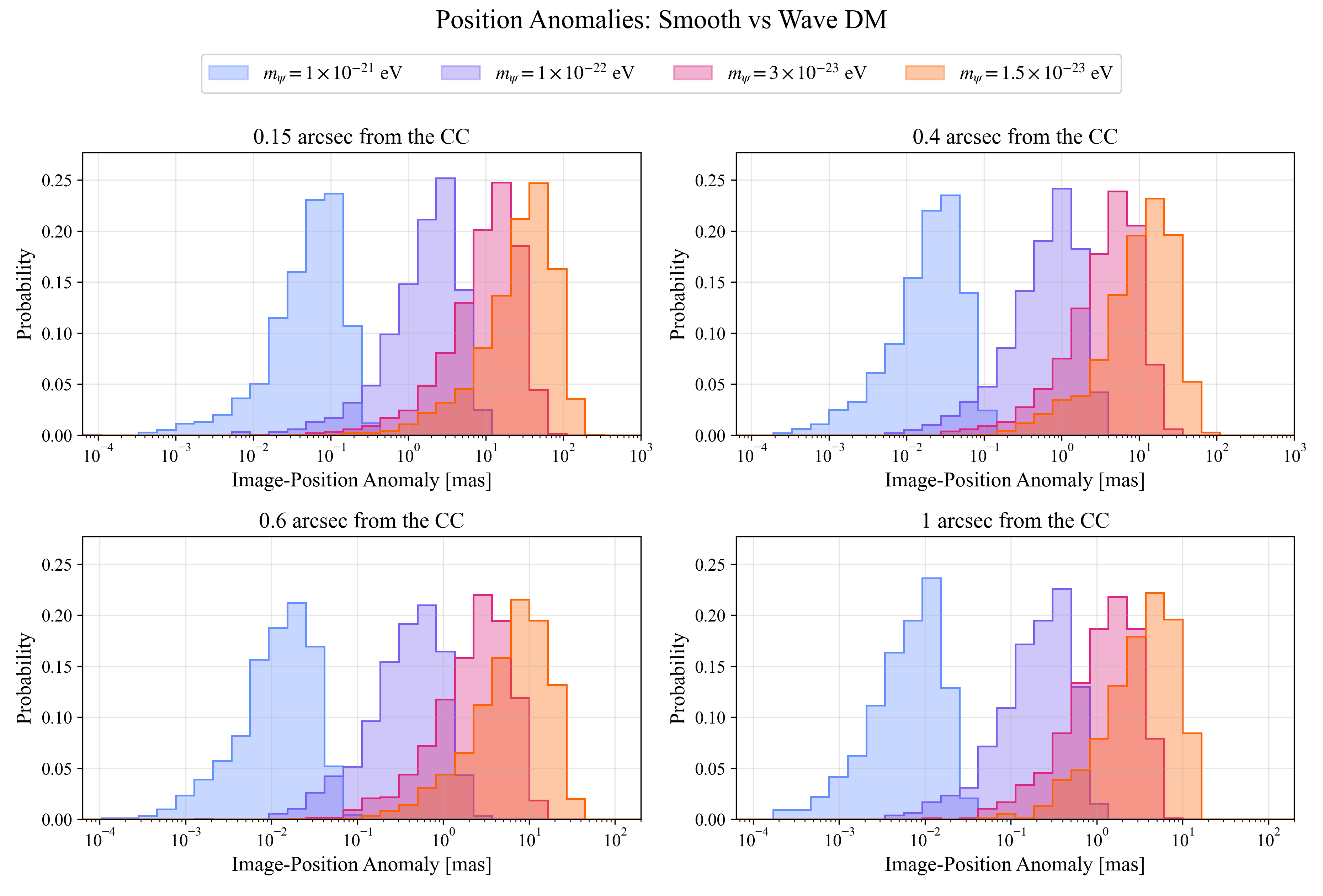}
    \caption{Position Anomalies from wave DM: Larger source with higher magnification (Image Plane Size $\sim 0.05 \arcsec$)}
    \label{fig:position_0.05}
\end{figure*}

\begin{figure*}[h]
    \centering
    \includegraphics[width=0.85\linewidth]{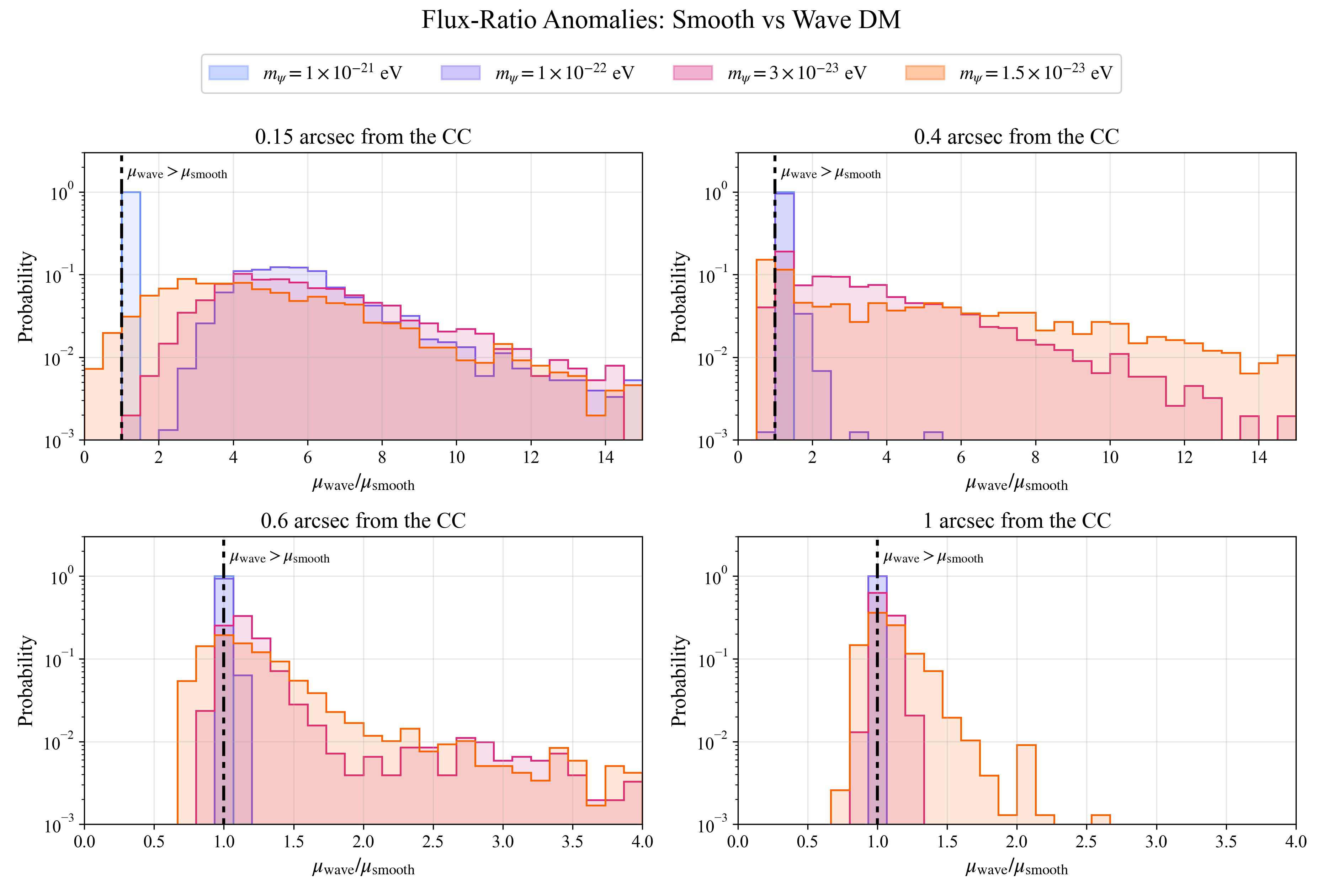}
    \caption{Flux-ratio Anomalies from wave DM: Larger source with higher magnification (Image Plane Size $\sim 0.05 \arcsec$)}
    \label{fig:flux_ratio_0.05}
\end{figure*}

Figure \ref{fig:position} and Figure \ref{fig:flux_ratio} are made using a size for the lensed knots in the image plane (as described in the previous section) using a typical source size and typical magnification. However, these results are sensitive to the size of the source. To demonstrate the effect of the source size we show the same position and flux-ratio anomaly plots for two cases -- a smaller source ($\sim 3$ pc) magnified by the lowest magnification in the region of our NFW critical curve ($\sim 60$) and a larger source size ($\sim 10$ pc) magnified by a much larger magnification ($\sim 1000$). Figures \ref{fig:position_0.005}, \ref{fig:flux_ratio_0.005} correspond to the smaller source while Figures \ref{fig:position_0.05}, \ref{fig:flux_ratio_0.05} correspond to the larger source. In general, the plots show trends consistent with what we report in the main text, the only difference being in the absolute values of the anomalies.

\section{Simulated Galaxy}
We show the Illustris simulated galaxy we used as the source in Figure \ref{fig:extended}. This galaxy image was made by solving the radiative transfer equation and represents an image taken through SDSS u filter. As mentioned in the main text, it comes from \cite{Torrey_2015}.

\begin{figure*}
    \centering
    \includegraphics[width=\linewidth]{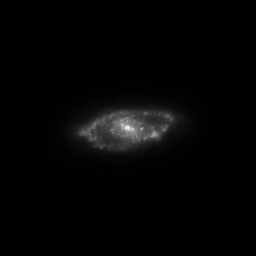}
    \caption{Source Galaxy used in making Figure \ref{fig:extended}}
    \label{fig:tng}
\end{figure*}

\section{Extended Source Lensing}

Predictions such as those in Figure \ref{fig:extended} were calculated using the 50 mas convergence map of the best-fit lens model for Abell 370 constructed with data from CANUCS (GTO:1208 and GO:3362, PI: Chris Willott, Adam Muzzin) \citep{canucs_abell370}. We use this convergence map as the ground truth or base smooth model over which we imprint the $\psi_{\rm DM}$ fluctuations. The difference in the observables generated from the two maps is treated as the anomaly. 

\clearpage

\bibliography{sample701}{}

@misc{sales2022baryonicsolutionschallengescosmological,
      title={Baryonic solutions and challenges for cosmological models of dwarf galaxies}, 
      author={Laura V. Sales and Andrew Wetzel and Azadeh Fattahi},
      year={2022},
      eprint={2206.05295},
      archivePrefix={arXiv},
      primaryClass={astro-ph.GA},
      url={https://arxiv.org/abs/2206.05295}, 
}

@article{Laroche_2022,
   title={Quantum fluctuations masquerade as haloes: bounds on ultra-light dark matter from quadruply imaged quasars},
   volume={517},
   ISSN={1365-2966},
   url={http://dx.doi.org/10.1093/mnras/stac2677},
   DOI={10.1093/mnras/stac2677},
   number={2},
   journal={Monthly Notices of the Royal Astronomical Society},
   publisher={Oxford University Press (OUP)},
   author={Laroche, Alexander and Gilman, Daniel and Li, Xinyu and Bovy, Jo and Du, Xiaolong},
   year={2022},
   month=Sept, pages={1867–1883} }

@article{Powell_2023,
   title={A lensed radio jet at milli-arcsecond resolution – II. Constraints on fuzzy dark matter from an extended gravitational arc},
   volume={524},
   ISSN={1745-3933},
   url={http://dx.doi.org/10.1093/mnrasl/slad074},
   DOI={10.1093/mnrasl/slad074},
   number={1},
   journal={Monthly Notices of the Royal Astronomical Society: Letters},
   publisher={Oxford University Press (OUP)},
   author={Powell, Devon M and Vegetti, Simona and McKean, J P and White, Simon D M and Ferreira, Elisa G M and May, Simon and Spingola, Cristiana},
   year={2023},
   month=June, pages={L84–L88} }

@article{Liu_2024,
   title={Time delay anomalies of fuzzy gravitational lenses},
   volume={110},
   ISSN={2470-0029},
   url={http://dx.doi.org/10.1103/PhysRevD.110.083536},
   DOI={10.1103/physrevd.110.083536},
   number={8},
   journal={Physical Review D},
   publisher={American Physical Society (APS)},
   author={Liu, Jianxiang and Gao, Zijun and Biesiada, Marek and Liao, Kai},
   year={2024},
   month=Oct }

@misc{lewis,
      title={Unveiling the Imperfections in Perfect External Shear Lens Models}, 
      author={Rommulus Francis Lewis and  Amruth Alfred, Alex Chow and Connor Bottrell and Jeremy Lim and Masamune Oguri and Jose M. Diego and Tom Broadhurst},
      year={in prep.},
      eprint={in prep.},
      archivePrefix={in prep.},
      primaryClass={astro-ph.GA},
      url={}, 
}

@article{amy,
    author = {Etherington, Amy and Nightingale, James W and Massey, Richard and Tam, Sut-Ieng and Cao, XiaoYue and Niemiec, Anna and He, Qiuhan and Robertson, Andrew and Li, Ran and Amvrosiadis, Aristeidis and Cole, Shaun and Diego, Jose M and Frenk, Carlos S and Frye, Brenda L and Harvey, David and Jauzac, Mathilde and Koekemoer, Anton M and Lagattuta, David J and Lange, Samuel and Limousin, Marceau and Mahler, Guillaume and Sirks, Ellen and Steinhardt, Charles L},
    title = {Strong gravitational lensing’s ‘external shear’ is not shear},
    journal = {Monthly Notices of the Royal Astronomical Society},
    volume = {531},
    number = {3},
    pages = {3684-3697},
    year = {2024},
    month = {07},
    issn = {0035-8711},
    doi = {10.1093/mnras/stae1375},
    url = {https://doi.org/10.1093/mnras/stae1375},
    eprint = {https://academic.oup.com/mnras/article-pdf/531/3/3684/58210991/stae1375.pdf},
}

@article{Miller_Jr_2025,
   title={A fuzzy situation eased: cold dark matter with multipoles can explain the double radio quad lens HS 0810+2554},
   volume={543},
   ISSN={1365-2966},
   url={http://dx.doi.org/10.1093/mnras/staf1650},
   DOI={10.1093/mnras/staf1650},
   number={4},
   journal={Monthly Notices of the Royal Astronomical Society},
   publisher={Oxford University Press (OUP)},
   author={Miller,Jr, John H and Williams, Liliya L R},
   year={2025},
   month=Oct, pages={3952–3966} }

@article{Lin_2018,
   title={Self-consistent construction of virialized wave dark matter halos},
   volume={97},
   ISSN={2470-0029},
   url={http://dx.doi.org/10.1103/PhysRevD.97.103523},
   DOI={10.1103/physrevd.97.103523},
   number={10},
   journal={Physical Review D},
   publisher={American Physical Society (APS)},
   author={Lin, Shan-Chang and Schive, Hsi-Yu and Wong, Shing-Kwong and Chiueh, Tzihong},
   year={2018},
   month=May }

@article{Bullock_2017,
   title={Small-Scale Challenges to the
                    <b>
                      <i>Λ</i>
                    </b>
                    CDM Paradigm},
   volume={55},
   ISSN={1545-4282},
   url={http://dx.doi.org/10.1146/annurev-astro-091916-055313},
   DOI={10.1146/annurev-astro-091916-055313},
   number={1},
   journal={Annual Review of Astronomy and Astrophysics},
   publisher={Annual Reviews},
   author={Bullock, James S. and Boylan-Kolchin, Michael},
   year={2017},
   month=Aug, pages={343–387} }

@misc{subversiveexternalshear,
  title = {The Subversive Role of Excessive External Shear in Concealing Lensing Anomalies},
  author = {Amruth Alfred and Shashpal Singh and Rommulus Francis Lewis and Alex Chow and Jeremy Lim and Masamune Oguri and Jose M. Diego and Tom Broadhurst},
  year = {2026},
  eprint = {2607.07709},
  archiveprefix = {arXiv},
  primaryclass = {astro-ph.CO},
  url = {https://arxiv.org/abs/2607.07709},
}

@article{Zhou:2026wda,
    author = "Zhou, Jiajun and Li, Zhengxiang and Alfred, Amruth and Gao, Ran and Lim, Jeremy and Zhu, Zong-Hong",
    title = "{Gravitational Lensing Predictions from Wave Simulations of Fuzzy Dark Matter}",
    eprint = "2607.20614",
    archivePrefix = "arXiv",
    primaryClass = "astro-ph.CO",
    doi = "10.3847/2041-8213/ae9a9e",
    journal = "Astrophys. J. Lett.",
    volume = "1008",
    number = "2",
    pages = "L58",
    year = "2026"
}

@article{Nierenberg_2019,
   title={Double dark matter vision: twice the number of compact-source lenses with narrow-line lensing and the WFC3 grism},
   volume={492},
   ISSN={1365-2966},
   url={http://dx.doi.org/10.1093/mnras/stz3588},
   DOI={10.1093/mnras/stz3588},
   number={4},
   journal={Monthly Notices of the Royal Astronomical Society},
   publisher={Oxford University Press (OUP)},
   author={Nierenberg, A M and Gilman, D and Treu, T and Brammer, G and Birrer, S and Moustakas, L and Agnello, A and Anguita, T and Fassnacht, C D and Motta, V and Peter, A H G and Sluse, D},
   year={2019},
   month=Dec, pages={5314–5335} }

@article{xu_2015,
   title={How well can cold dark matter substructures account for the observed radio flux-ratio anomalies},
   volume={447},
   ISSN={0035-8711},
   url={http://dx.doi.org/10.1093/mnras/stu2673},
   DOI={10.1093/mnras/stu2673},
   number={4},
   journal={Monthly Notices of the Royal Astronomical Society},
   publisher={Oxford University Press (OUP)},
   author={{Xu}, Dandan and Sluse, Dominique and Gao, Liang and Wang, Jie and Frenk, Carlos and Mao, Shude and Schneider, Peter and Springel, Volker},
   year={2015},
   month=Jan, pages={3189–3206} }

@article{Amruth_nature,
  title = {Einstein rings modulated by wavelike dark matter from anomalies in gravitationally lensed images},
  volume = {7},
  doi = {10.1038/s41550-023-01943-9},
  number = {6},
  journal = {Nature Astronomy},
  author = {Amruth, Alfred and Broadhurst, Tom and Lim, Jeremy and Oguri, Masamune and Smoot, George F. and Diego, Jose M. and Leung, Enoch and Emami, Razieh and Li, Juno and Chiueh, Tzihong and et al.},
  year = {2023},
  month = {Apr},
  pages = {736–747},
}

@article{chan,
  title = {Multiple Images and Flux Ratio Anomaly of Fuzzy Gravitational Lenses},
  author = {Chan, James H. H. and Schive, Hsi-Yu and Wong, Shing-Kwong and Chiueh, Tzihong and Broadhurst, Tom},
  journal = {Phys. Rev. Lett.},
  volume = {125},
  issue = {11},
  pages = {111102},
  numpages = {6},
  year = {2020},
  month = {Sep},
  publisher = {American Physical Society},
  doi = {10.1103/PhysRevLett.125.111102},
  url = {https://link.aps.org/doi/10.1103/PhysRevLett.125.111102}
}

@article{Hui_2021,
   title={Wave Dark Matter},
   volume={59},
   ISSN={1545-4282},
   url={http://dx.doi.org/10.1146/annurev-astro-120920-010024},
   DOI={10.1146/annurev-astro-120920-010024},
   number={1},
   journal={Annual Review of Astronomy and Astrophysics},
   publisher={Annual Reviews},
   author={Hui, Lam},
   year={2021},
   month=Sept, pages={247–289} }

@BOOK{schneider,
       author = {{Schneider}, Peter and {Ehlers}, J{\"u}rgen and {Falco}, Emilio E.},
        title = "{Gravitational Lenses}",
         year = 1992,
          doi = {10.1007/978-3-662-03758-4},
       adsurl = {https://ui.adsabs.harvard.edu/abs/1992grle.book.....S}
}

@ARTICLE{kawai_wavedm,
       author = {{Kawai}, Hiroki and {Oguri}, Masamune and {Amruth}, Alfred and {Broadhurst}, Tom and {Lim}, Jeremy},
        title = "{An Analytic Model for the Subgalactic Matter Power Spectrum in Fuzzy Dark Matter Halos}",
      journal = {\apj},
         year = 2022,
        month = jan,
       volume = {925},
       number = {1},
          eid = {61},
        pages = {61},
          doi = {10.3847/1538-4357/ac39a2},
archivePrefix = {arXiv},
       eprint = {2109.04704},
 primaryClass = {astro-ph.CO},
       adsurl = {https://ui.adsabs.harvard.edu/abs/2022ApJ...925...61K}
}

@article{Abe_wavedm,
   title={Analytic approach to astrometric perturbations of critical curves by substructures},
   volume={109},
   ISSN={2470-0029},
   url={http://dx.doi.org/10.1103/PhysRevD.109.083517},
   DOI={10.1103/physrevd.109.083517},
   number={8},
   journal={Physical Review D},
   publisher={American Physical Society (APS)},
   author={Abe, Katsuya T. and Kawai, Hiroki and Oguri, Masamune},
   year={2024},
   month=Apr }

@misc{skewed_microlensing,
      title={Dark Matter distinguished by skewed microlensing in the "Dragon Arc"}, 
      author={Tom Broadhurst and Sung Kei Li and Amruth Alfred and Jose M. Diego and Paloma Morilla and Patrick L. Kelly and Fengwu Sun and Masamune Oguri and Hayley Williams and Rogier Windhorst and Adi Zitrin and Katsuya T. Abe and Wenlei Chen and Yoshinobu Fudamoto and Hiroki Kawai and Jeremy Lim and Tao Liu and Ashish K. Meena and Jose M. Palencia and George F. Smoot and Liliya L. R. Williams},
      year={2024},
      eprint={2405.19422},
      archivePrefix={arXiv},
      primaryClass={astro-ph.CO},
      url={https://arxiv.org/abs/2405.19422}, 
}

@ARTICLE{canucs_abell370,
       author = {{Gledhill}, Rachel and {Strait}, Victoria and {Desprez}, Guillaume and {Rihtar{\v{s}}i{\v{c}}}, Gregor and {Brada{\v{c}}}, Maru{\v{s}}a and {Brammer}, Gabriel and {Willott}, Chris J. and {Martis}, Nicholas and {Sawicki}, Marcin and {Noirot}, Ga{\"e}l and et al.},
        title = "{CANUCS: An Updated Mass and Magnification Model of A370 with JWST}",
      journal = {\apj},
         year = 2024,
        month = oct,
       volume = {973},
       number = {2},
          eid = {77},
        pages = {77},
          doi = {10.3847/1538-4357/ad684a},
archivePrefix = {arXiv},
       eprint = {2403.07062},
 primaryClass = {astro-ph.GA},
       adsurl = {https://scixplorer.org/abs/2024ApJ...973...77G}
}

@article{jwst_slice,
   title={Strong LensIng and Cluster Evolution (SLICE) with JWST: Early Results, Lens Models, and High-redshift Detections},
   volume={1001},
   ISSN={1538-4357},
   url={http://dx.doi.org/10.3847/1538-4357/ae41b0},
   DOI={10.3847/1538-4357/ae41b0},
   number={1},
   journal={The Astrophysical Journal},
   publisher={American Astronomical Society},
   author={Cerny, Catherine and Mahler, Guillaume and Sharon, Keren and Jauzac, Mathilde and Khullar, Gourav and Beauchesne, Benjamin and Diego, Jose M. and Lagattuta, David J. and Limousin, Marceau and Patel, Nency R. and Richard, Johan and Cornil-Baïotto, Carla and Gladders, Michael D. and Werner, Stephane V. and Doppel, Jessica E. and Floyd, Benjamin and Gonzalez, Anthony H. and Massey, Richard J. and Montes, Mireia and Bayliss, Matthew B. and Bleem, Lindsey E. and Canning, Rebecca E. A. and Edge, Alastair C. and McDonald, Michael and Natarajan, Priyamvada and Stark, Antony A. and Gassis, Raven},
   year={2026},
   month=Apr, pages={60} }

@misc{oguri_venus,
      title={VENUS: Strong Lens Mass Models and Einstein Radii of 60 Galaxy Clusters}, 
      author={Masamune Oguri and Vasily Kokorev and Shun Nishida and Yoshinobu Fudamoto and Seiji Fujimoto and Dan Coe and Johan Richard and Jose M. Diego and Fengwu Sun and Lukas J. Furtak and Maruša Bradač and Larry D. Bradley and John Chisholm and Christopher J. Conselice and Miroslava Dessauges-Zavadsky and Henry C. Ferguson and Steven L. Finkelstein and Brenda L. Frye and Mauro González-Otero and Tiger Yu-Yang Hsiao and Kotaro Kohno and Ray A. Lucas and José M. Palencia and Richard Pan and Massimo Ricotti and Gregor Rihtaršič and Luke Robbins and Chris Willott},
      year={2026},
      eprint={2611.08630},
      archivePrefix={arXiv},
      primaryClass={astro-ph.CO},
      url={https://arxiv.org/abs/2611.08630}, 
}

@misc{sn_ares,
      title={SN Ares: A Strongly Lensed Type IIb Supernova at z=1.276 with a Predicted 70-Year Time Delay}, 
      author={Conor Larison and Justin D. R. Pierel and Matthew Siebert and Tom Resseguier and Lukas J. Furtak and Masamune Oguri and Gavin S. Farley and Hollis B. Akins and Yoshihisa Asada and Rachel Bezanson and Maruša Bradač and Gabriel Brammer and John Chisholm and Dan Coe and Pratika Dayal and Henry C. Ferguson and Steven L. Finkelstein and Seiji Fujimoto and Tomokazu Kiyota and Anton M. Koekemoer and Vasily Kokorev and Minami Nakane and Masami Ouchi and Richard Pan and Casey Papovich and Johan Richard and Luke Robbins and Fengwu Sun and Kana Takechi and Tommaso Treu and Chris Willott and Hiroto Yanagisawa and Abdurro'uf and Joseph F. V. Allingham and Ricardo O. Amorín and Franz E. Bauer and Larry Bradley and Mateusz Bronikowski and Christopher J. Conselice and David A. Coulter and James M. DerKacy and José M. Diego and Eiichi Egami and Andreas L. Faisst and Ori D. Fox and Brenda L. Frye and Yoshinobu Fudamoto and Mauro González-Otero and Massimo Griggio and Nimish P. Hathi and Tiger Yu-Yang Hsiao and Saurabh W. Jha and Y. Jiménez-Teja and Jeyhan S. Kartaltepe and Gourav Khullar and Zachary G. Lane and Paulo A. A. Lopes and Ray A. Lucas and Georgios E. Magdis and Matteo Messa and Rohan P. Naidu and Rafael Ortiz III and Massimo Pascale and Armin Rest and Massimo Ricotti and Melissa Shahbandeh and William Sheu and Koji Shukawa and Rogier A. Windhorst and Anita Zanella and Yossef Zenati and Adi Zitrin},
      year={2026},
      eprint={2610.33161},
      archivePrefix={arXiv},
      primaryClass={astro-ph.HE},
      url={https://arxiv.org/abs/2610.33161}, 
}

@misc{sn_helios,
      title={SN Helios: A Multiply Imaged Type II Supernova Opening Time-Delay Cosmography beyond redshift of 3}, 
      author={Seiji Fujimoto and Conor Larison and Justin D. R. Pierel and Lukas J. Furtak and Masamune Oguri and Adi Zitrin and Jose M. Diego and Keren Sharon and David A. Coulter and Gabriel Brammer and Vasily Kokorev and Chelsea Nash and Pedram Abedi and Christa DeCoursey and Armin Rest and Andreas L. Faisst and Brenda L. Frye and Tiger Yu-Yang Hsiao and Kohei Inayoshi and Kotaro Kohno and Jorryt Matthee and Matteo Messa and Yoshiaki Ono and Fengwu Sun and Eros Vanzella and Rogier A. Windhorst and Abdurro'uf and Aadya Agrawal and Joseph F. V. Allingham and Yoshihisa Asada and Hakim Atek and Maruša Bradač and Larry D. Bradley and Mateusz Bronikowski and Dan Coe and Christopher J. Conselice and Pratika Dayal and Eiichi Egami and Michael Engesser and Gavin Scott Farley and Qinyue Fei and Ori D. Fox and Yoshinobu Fudamoto and Miriam Golubchik and Yuichi Harikane and Gourav Khullar and Tomokazu Kiyota and Paulo A. A. Lopes and Ray A. Lucas and Guillaume Mahler and Ashish Kumar Meena and Rohan P. Naidu and Gautham Narayan and Gaël Noirot and Pascal A. Oesch and Masami Ouchi and José María Palencia and Massimo Pascale and Luke Robbins and M. R. Siebert and Roberta Tripodi and Francesco Valentino and Darach Watson and Hayley Williams and Hiroto Yanagisawa and Anita Zanella},
      year={2026},
      eprint={2609.30440},
      archivePrefix={arXiv},
      primaryClass={astro-ph.GA},
      url={https://arxiv.org/abs/2609.30440}, 
}

@article{Torrey_2015,
   title={Synthetic galaxy images and spectra from the Illustris simulation},
   volume={447},
   ISSN={0035-8711},
   url={http://dx.doi.org/10.1093/mnras/stu2592},
   DOI={10.1093/mnras/stu2592},
   number={3},
   journal={Monthly Notices of the Royal Astronomical Society},
   publisher={Oxford University Press (OUP)},
   author={Torrey, Paul and Snyder, Gregory F. and Vogelsberger, Mark and Hayward, Christopher C. and Genel, Shy and Sijacki, Debora and Springel, Volker and Hernquist, Lars and Nelson, Dylan and Kriek, Mariska and Pillepich, Annalisa and Sales, Laura V. and McBride, Cameron K.},
   year={2015},
   month=Jan, pages={2753–2771} }

@article{Nelson_2015,
   title={The illustris simulation: Public data release},
   volume={13},
   ISSN={2213-1337},
   url={http://dx.doi.org/10.1016/j.ascom.2015.09.003},
   DOI={10.1016/j.ascom.2015.09.003},
   journal={Astronomy and Computing},
   publisher={Elsevier BV},
   author={Nelson, D. and Pillepich, A. and Genel, S. and Vogelsberger, M. and Springel, V. and Torrey, P. and Rodriguez-Gomez, V. and Sijacki, D. and Snyder, G.F. and Griffen, B. and Marinacci, F. and Blecha, L. and Sales, L. and Xu, D. and Hernquist, L.},
   year={2015},
   month=Nov, pages={12–37} }

@article{Vogelsberger_2014,
   title={Introducing the Illustris Project: simulating the coevolution of dark and visible matter in the Universe},
   volume={444},
   ISSN={1365-2966},
   url={http://dx.doi.org/10.1093/mnras/stu1536},
   DOI={10.1093/mnras/stu1536},
   number={2},
   journal={Monthly Notices of the Royal Astronomical Society},
   publisher={Oxford University Press (OUP)},
   author={Vogelsberger, Mark and Genel, Shy and Springel, Volker and Torrey, Paul and Sijacki, Debora and Xu, Dandan and Snyder, Greg and Nelson, Dylan and Hernquist, Lars},
   year={2014},
   month=Aug, pages={1518–1547} }

@misc{gilman_wavedm_cluster,
      title={Statistical imprints of wave-like dark matter on multiply-imaged galaxies in strong cluster lenses from JWST}, 
      author={Nino Ephremidze and Daniel Gilman and Cora Dvorkin},
      year={2026},
      eprint={2605.30649},
      archivePrefix={arXiv},
      primaryClass={astro-ph.CO},
      url={https://arxiv.org/abs/2605.30649}, 
}

@ARTICLE{cohen_2024,
       author = {{Cohen}, Jacob S. and {Fassnacht}, Christopher D. and {O'Riordan}, Conor M. and {Vegetti}, Simona},
        title = "{General multipoles and their implications for dark matter inference}",
      journal = {\mnras},
         year = 2024,
        month = jul,
       volume = {531},
       number = {3},
        pages = {3431-3443},
          doi = {10.1093/mnras/stae1228},
archivePrefix = {arXiv},
       eprint = {2403.08895},
 primaryClass = {astro-ph.CO},
       adsurl = {https://ui.adsabs.harvard.edu/abs/2024MNRAS.531.3431C}
}

@article{Mao_1998,
   title={Evidence for substructure in lens galaxies?},
   volume={295},
   ISSN={1365-2966},
   url={http://dx.doi.org/10.1046/j.1365-8711.1998.01319.x},
   DOI={10.1046/j.1365-8711.1998.01319.x},
   number={3},
   journal={Monthly Notices of the Royal Astronomical Society},
   publisher={Oxford University Press (OUP)},
   author={Mao, Shude and Schneider, Peter},
   year={1998},
   month=Apr, pages={587–594} }

@article{Keeton_2005,
   title={Identifying Lenses with Small‐Scale Structure. II. Fold Lenses},
   volume={635},
   ISSN={1538-4357},
   url={http://dx.doi.org/10.1086/497324},
   DOI={10.1086/497324},
   number={1},
   journal={The Astrophysical Journal},
   publisher={American Astronomical Society},
   author={Keeton, Charles R. and Gaudi, B. Scott and Petters, A. O.},
   year={2005},
   month=Dec, pages={35–59} }

@article{Hsueh_2018,
   title={Flux-ratio anomalies from discs and other baryonic structures in the Illustris simulation},
   volume={475},
   ISSN={1365-2966},
   url={http://dx.doi.org/10.1093/mnras/stx3320},
   DOI={10.1093/mnras/stx3320},
   number={2},
   journal={Monthly Notices of the Royal Astronomical Society},
   publisher={Oxford University Press (OUP)},
   author={Hsueh, Jen-Wei and Despali, Giulia and Vegetti, Simona and Xu, Dandan and Fassnacht, Christopher D and Metcalf, R Benton},
   year={2018},
   month=Jan, pages={2438–2451} }

@article{Williams_2024,
doi = {10.3847/1538-4357/ad1660},
url = {https://doi.org/10.3847/1538-4357/ad1660},
year = {2024},
month = {jan},
publisher = {The American Astronomical Society},
volume = {961},
number = {2},
pages = {200},
author = {Williams, Liliya L. R. and Kelly, Patrick L. and Treu, Tommaso and Amruth, Alfred and Diego, Jose M. and Li, Sung Kei and Meena, Ashish K. and Zitrin, Adi and Broadhurst, Thomas J. and Filippenko, Alexei V.},
title = {Flashlights: Properties of Highly Magnified Images Near Cluster Critical Curves in the Presence of Dark Matter Subhalos},
journal = {The Astrophysical Journal}
}

@article{Ji_2025,
doi = {10.3847/1538-4357/ada76a},
url = {https://doi.org/10.3847/1538-4357/ada76a},
year = {2025},
month = {feb},
publisher = {The American Astronomical Society},
volume = {980},
number = {2},
pages = {190},
author = {Ji, Lingyuan and Dai, Liang},
title = {Effects of Subhalos on Interpreting Highly Magnified Sources Near Lensing Caustics},
journal = {The Astrophysical Journal}
}

@article{Dai_2020,
   title={Asymmetric surface brightness structure of caustic crossing arc in SDSS J1226+2152: a case for dark matter substructure},
   volume={495},
   ISSN={1365-2966},
   url={http://dx.doi.org/10.1093/mnras/staa1355},
   DOI={10.1093/mnras/staa1355},
   number={3},
   journal={Monthly Notices of the Royal Astronomical Society},
   publisher={Oxford University Press (OUP)},
   author={Dai, Liang and Kaurov, Alexander A and Sharon, Keren and Florian, Michael and Miralda-Escudé, Jordi and Venumadhav, Tejaswi and Frye, Brenda and Rigby, Jane R and Bayliss, Matthew},
   year={2020},
   month=Jan, pages={3192–3208} }

@article{Palencia_2025,
   title={Signatures of fuzzy dark matter inside radial critical curves},
   volume={701},
   ISSN={1432-0746},
   url={http://dx.doi.org/10.1051/0004-6361/202555778},
   DOI={10.1051/0004-6361/202555778},
   journal={Astronomy \&amp; Astrophysics},
   publisher={EDP Sciences},
   author={Palencia, J. M. and Morilla, P. and Li, S. K. and Diego, J. M. and Alfred, A. and Broadhurst, T. J. and Kavanagh, B. J. and Lim, J.},
   year={2025},
   month=Aug, pages={A24} }

@misc{perera2026,
      title={Dents in the Mirror: A Novel Probe of Dark Matter Substructure in Galaxy Clusters from the Astrometric Asymmetry of Lensed Arcs}, 
      author={Derek Perera and Daniel Gilman and Liliya L. R. Williams and Liang Dai and Xiaolong Du and Gregor Rihtarsic and Joaquin Becerra-Espinoza and Allison Keen},
      year={2026},
      eprint={2511.04748},
      archivePrefix={arXiv},
      primaryClass={astro-ph.CO},
      doi={https://doi.org/10.1093/mnras/stag486},
      url={https://arxiv.org/abs/2511.04748}, 
}

@article{Hartley_2019,
   title={Strong lensing reveals jets in a sub-microJy radio-quiet quasar},
   volume={485},
   ISSN={1365-2966},
   url={http://dx.doi.org/10.1093/mnras/stz510},
   DOI={10.1093/mnras/stz510},
   number={3},
   journal={Monthly Notices of the Royal Astronomical Society},
   publisher={Oxford University Press (OUP)},
   author={Hartley, P and Jackson, N and Sluse, D and Stacey, H R and Vives-Arias, H},
   year={2019},
   month=Feb, pages={3009–3023} }

@misc{hou2026,
      title={Flux-ratio anomalies in cusp quasars reveal dark matter beyond CDM}, 
      author={Siyuan Hou and Shucheng Xiang and Yue-Lin Sming Tsai and Daneng Yang and Yiping Shu and Nan Li and Jiang Dong and Zizhao He and Guoliang Li and Yizhong Fan},
      year={2026},
      eprint={2601.16818},
      archivePrefix={arXiv},
      primaryClass={astro-ph.CO},
      url={https://arxiv.org/abs/2601.16818}, 
}

@article{Gilman_2017,
   title={Strong lensing signatures of luminous structure and substructure in early-type galaxies},
   ISSN={1365-2966},
   url={http://dx.doi.org/10.1093/mnras/stx158},
   DOI={10.1093/mnras/stx158},
   journal={Monthly Notices of the Royal Astronomical Society},
   publisher={Oxford University Press (OUP)},
   author={Gilman, Daniel and Agnello, Adriano and Treu, Tommaso and Keeton, Charles R. and Nierenberg, Anna M.},
   year={2017},
   month=Jan, pages={stx158} }

@misc{feng_2026,
      title={Can third- and fourth-order multipoles plus radial variation of iso-density ellipses explain the observed flux ratios in B1422$+$231? YES, and a lesson learned from a TNG100 lensing galaxy sample}, 
      author={Ruizhe Feng and Dandan Xu and Dominique Sluse and Giulia Despali and Anowar Shajib and Cai-Na Hao},
      year={2026},
      eprint={2607.11559},
      archivePrefix={arXiv},
      primaryClass={astro-ph.GA},
      url={https://arxiv.org/abs/2607.11559}, 
}

@article{Weinberg_2015,
   title={Cold dark matter: Controversies on small scales},
   volume={112},
   ISSN={1091-6490},
   url={http://dx.doi.org/10.1073/pnas.1308716112},
   DOI={10.1073/pnas.1308716112},
   number={40},
   journal={Proceedings of the National Academy of Sciences},
   publisher={National Academy of Sciences},
   author={Weinberg, David H. and Bullock, James S. and Governato, Fabio and Kuzio de Naray, Rachel and Peter, Annika H. G.},
   year={2015},
   month=Feb, pages={12249–12255} }

@article{Hu_2000,
   title={Fuzzy Cold Dark Matter: The Wave Properties of Ultralight Particles},
   volume={85},
   ISSN={1079-7114},
   url={http://dx.doi.org/10.1103/PhysRevLett.85.1158},
   DOI={10.1103/physrevlett.85.1158},
   number={6},
   journal={Physical Review Letters},
   publisher={American Physical Society (APS)},
   author={Hu, Wayne and Barkana, Rennan and Gruzinov, Andrei},
   year={2000},
   month=Aug, pages={1158–1161} }

@ARTICLE{planck,
       author = {{{Planck Collaboration}} and {Aghanim}, N. and {Akrami}, Y. and {Ashdown}, M. and {Aumont}, J. and {Baccigalupi}, C. and {Ballardini}, M. and {Banday}, A.~J. and {Barreiro}, R.~B. and {Bartolo}, N. and others},
        title = "{Planck 2018 results. VI. Cosmological parameters}",
      journal = {\aap},
         year = 2020,
        month = sep,
       volume = {641},
          eid = {A6},
        pages = {A6},
          doi = {10.1051/0004-6361/201833910},
archivePrefix = {arXiv},
       eprint = {1807.06209},
 primaryClass = {astro-ph.CO},
       adsurl = {https://scixplorer.org}
}

@ARTICLE{zwicky,
       author = {{Zwicky}, F.},
        title = "{Die Rotverschiebung von extragalaktischen Nebeln}",
      journal = {Helvetica Physica Acta},
         year = 1933,
        month = jan,
       volume = {6},
        pages = {110-127},
       adsurl = {https://scixplorer.org/abs/1933AcHPh...6..110Z}
}

@ARTICLE{rubin_1970,
       author = {{Rubin}, Vera C. and {Ford}, Jr., W. Kent},
        title = "{Rotation of the Andromeda Nebula from a Spectroscopic Survey of Emission Regions}",
      journal = {\apj},
         year = 1970,
        month = feb,
       volume = {159},
        pages = {379},
          doi = {10.1086/150317},
       adsurl = {https://scixplorer.org/abs/1970ApJ...159..379R}
}

@ARTICLE{schive_2014,
       author = {{Schive}, Hsi-Yu and {Chiueh}, Tzihong and {Broadhurst}, Tom},
        title = "{Cosmic structure as the quantum interference of a coherent dark wave}",
      journal = {Nature Physics},
         year = 2014,
        month = jul,
       volume = {10},
       number = {7},
        pages = {496-499},
          doi = {10.1038/nphys2996},
archivePrefix = {arXiv},
       eprint = {1406.6586},
 primaryClass = {astro-ph.GA},
       adsurl = {https://scixplorer.org/abs/2014NatPh..10..496S}
}

@article{Mocz_2019,
   title={First Star-Forming Structures in Fuzzy Cosmic Filaments},
   volume={123},
   ISSN={1079-7114},
   url={http://dx.doi.org/10.1103/PhysRevLett.123.141301},
   DOI={10.1103/physrevlett.123.141301},
   number={14},
   journal={Physical Review Letters},
   publisher={American Physical Society (APS)},
   author={Mocz, Philip and Fialkov, Anastasia and Vogelsberger, Mark and Becerra, Fernando and Amin, Mustafa A. and Bose, Sownak and Boylan-Kolchin, Michael and Chavanis, Pierre-Henri and Hernquist, Lars and Lancaster, Lachlan and Marinacci, Federico and Robles, Victor H. and Zavala, Jesús},
   year={2019},
   month=Oct }

@article{Mocz_2017,
   title={Galaxy formation with BECDM – I. Turbulence and relaxation of idealized haloes},
   volume={471},
   ISSN={1365-2966},
   url={http://dx.doi.org/10.1093/mnras/stx1887},
   DOI={10.1093/mnras/stx1887},
   number={4},
   journal={Monthly Notices of the Royal Astronomical Society},
   publisher={Oxford University Press (OUP)},
   author={Mocz, Philip and Vogelsberger, Mark and Robles, Victor H. and Zavala, Jesús and Boylan-Kolchin, Michael and Fialkov, Anastasia and Hernquist, Lars},
   year={2017},
   month=July, pages={4559–4570} }

@article{Veltmaat_2018,
   title={Formation and structure of ultralight bosonic dark matter halos},
   volume={98},
   ISSN={2470-0029},
   url={http://dx.doi.org/10.1103/PhysRevD.98.043509},
   DOI={10.1103/physrevd.98.043509},
   number={4},
   journal={Physical Review D},
   publisher={American Physical Society (APS)},
   author={Veltmaat, Jan and Niemeyer, Jens C. and Schwabe, Bodo},
   year={2018},
   month=Aug }

@article{Irsic_2016,
   title={The Lyman-alpha forest power spectrum from the XQ-100 Legacy Survey},
   ISSN={1365-2966},
   url={http://dx.doi.org/10.1093/mnras/stw3372},
   DOI={10.1093/mnras/stw3372},
   journal={Monthly Notices of the Royal Astronomical Society},
   publisher={Oxford University Press (OUP)},
   author={Iršič, Vid and Viel, Matteo and Berg, Trystyn A. M. and D’Odorico, Valentina and Haehnelt, Martin G. and Cristiani, Stefano and Cupani, Guido and Kim, Tae-Sun and López, Sebastian and Ellison, Sara and Becker, George D. and Christensen, Lise and Denney, Kelly D. and Worseck, Gábor and Bolton, James S.},
   year={2016},
   month=Dec, pages={stw3372} }

@ARTICLE{dalal_2022,
       author = {{Dalal}, Neal and {Kravtsov}, Andrey},
        title = "{Excluding fuzzy dark matter with sizes and stellar kinematics of ultrafaint dwarf galaxies}",
      journal = {\prd},
         year = 2022,
        month = sep,
       volume = {106},
       number = {6},
          eid = {063517},
        pages = {063517},
          doi = {10.1103/PhysRevD.106.063517},
archivePrefix = {arXiv},
       eprint = {2203.05750},
 primaryClass = {astro-ph.CO},
       adsurl = {https://scixplorer.org/abs/2022PhRvD.106f3517D}
}

@article{Ferreira_2021,
   title={Ultra-light dark matter},
   volume={29},
   ISSN={1432-0754},
   url={http://dx.doi.org/10.1007/s00159-021-00135-6},
   DOI={10.1007/s00159-021-00135-6},
   number={1},
   journal={The Astronomy and Astrophysics Review},
   publisher={Springer Science and Business Media LLC},
   author={Ferreira, Elisa G. M.},
   year={2021},
   month=Sept }

@article{Biggs_2004,
   title={Radio, optical and infrared observations of CLASS B0128+437},
   volume={350},
   ISSN={1365-2966},
   url={http://dx.doi.org/10.1111/j.1365-2966.2004.07701.x},
   DOI={10.1111/j.1365-2966.2004.07701.x},
   number={3},
   journal={Monthly Notices of the Royal Astronomical Society},
   publisher={Oxford University Press (OUP)},
   author={Biggs, A. D. and Browne, I. W. A. and Jackson, N. J. and York, T. and Norbury, M. A. and McKean, J. P. and Phillips, P. M.},
   year={2004},
   month=May, pages={949–961} }

@ARTICLE{spingola_2018,
       author = {{Spingola}, C. and {McKean}, J.~P. and {Auger}, M.~W. and {Fassnacht}, C.~D. and {Koopmans}, L.~V.~E. and {Lagattuta}, D.~J. and {Vegetti}, S.},
        title = "{SHARP - V. Modelling gravitationally lensed radio arcs imaged with global VLBI observations}",
      journal = {\mnras},
         year = 2018,
        month = aug,
       volume = {478},
       number = {4},
        pages = {4816-4829},
          doi = {10.1093/mnras/sty1326},
archivePrefix = {arXiv},
       eprint = {1807.05566},
 primaryClass = {astro-ph.GA},
       adsurl = {https://scixplorer.org/abs/2018MNRAS.478.4816S}
}

@Article{matplotlib,
  Author    = {Hunter, J. D.},
  Title     = {Matplotlib: A 2D graphics environment},
  Journal   = {Computing in Science \& Engineering},
  Volume    = {9},
  Number    = {3},
  Pages     = {90--95},
  publisher = {IEEE COMPUTER SOC},
  doi       = {10.1109/MCSE.2007.55},
  year      = 2007
}

@ARTICLE{astropy_1,
       author = {{Astropy Collaboration} and {Robitaille}, Thomas P. and {Tollerud}, Erik J. and {Greenfield}, Perry and {Droettboom}, Michael and {Bray}, Erik and {Aldcroft}, Tom and {Davis}, Matt and {Ginsburg}, Adam and {Price-Whelan}, Adrian M. and et al.},
        title = "{Astropy: A community Python package for astronomy}",
      journal = {\aap},
         year = 2013,
        month = oct,
       volume = {558},
          eid = {A33},
        pages = {A33},
          doi = {10.1051/0004-6361/201322068},
archivePrefix = {arXiv},
       eprint = {1307.6212},
 primaryClass = {astro-ph.IM},
       adsurl = {https://scixplorer.org/abs/2013A&A...558A..33A}
}

@ARTICLE{astropy_2,
       author = {{Astropy Collaboration} and {Price-Whelan}, A.~M. and {Sip{\H{o}}cz}, B.~M. and {G{\"u}nther}, H.~M. and {Lim}, P.~L. and {Crawford}, S.~M. and {Conseil}, S. and {Shupe}, D.~L. and {Craig}, M.~W. and {Dencheva}, N. and et al.},
        title = "{The Astropy Project: Building an Open-science Project and Status of the v2.0 Core Package}",
      journal = {\aj},
         year = 2018,
        month = sep,
       volume = {156},
       number = {3},
          eid = {123},
        pages = {123},
          doi = {10.3847/1538-3881/aabc4f},
archivePrefix = {arXiv},
       eprint = {1801.02634},
 primaryClass = {astro-ph.IM},
       adsurl = {https://scixplorer.org/abs/2018AJ....156..123A}
}

@ARTICLE{astropy_3,
       author = {{Astropy Collaboration} and {Price-Whelan}, Adrian M. and {Lim}, Pey Lian and {Earl}, Nicholas and {Starkman}, Nathaniel and {Bradley}, Larry and {Shupe}, David L. and {Patil}, Aarya A. and {Corrales}, Lia and {Brasseur}, C.~E. and et al.},
        title = "{The Astropy Project: Sustaining and Growing a Community-oriented Open-source Project and the Latest Major Release (v5.0) of the Core Package}",
      journal = {\apj},
         year = 2022,
        month = aug,
       volume = {935},
       number = {2},
          eid = {167},
        pages = {167},
          doi = {10.3847/1538-4357/ac7c74},
archivePrefix = {arXiv},
       eprint = {2206.14220},
 primaryClass = {astro-ph.IM},
       adsurl = {https://scixplorer.org/abs/2022ApJ...935..167A}
}

@misc{flashlights,
      title={Flashlights: More than A Dozen High-Significance Microlensing Events of Extremely Magnified Stars in Galaxies at Redshifts z=0.7-1.5}, 
      author={Patrick L. Kelly and Wenlei Chen and Amruth Alfred and Thomas J. Broadhurst and Jose M. Diego and Najmeh Emami and Alexei V. Filippenko and Allison Keen and Sung Kei Li and Jeremy Lim and Ashish K. Meena and Masamune Oguri and Claudia Scarlata and Tommaso Treu and Hayley Williams and Liliya L. R. Williams and Rui Zhou and Adi Zitrin and Ryan J. Foley and Saurabh W. Jha and Nick Kaiser and Vihang Mehta and Steven Rieck and Laura Salo and Nathan Smith and Daniel R. Weisz},
      year={2022},
      eprint={2211.02670},
      archivePrefix={arXiv},
      primaryClass={astro-ph.CO},
      url={https://arxiv.org/abs/2211.02670}, 
}

@article{3mlensing,
   title={Imaging dark matter at the smallest scales with <i>z</i>≈1 lensed stars},
   volume={689},
   ISSN={1432-0746},
   url={http://dx.doi.org/10.1051/0004-6361/202450474},
   DOI={10.1051/0004-6361/202450474},
   journal={Astronomy \&amp; Astrophysics},
   publisher={EDP Sciences},
   author={Diego, Jose M. and Kei Li, Sung and Amruth, Alfred and Meena, Ashish K. and Broadhurst, Tom J. and Kelly, Patrick L. and Filippenko, Alexei V. and Williams, Liliya L. R. and Zitrin, Adi and Harris, William E. and Reina-Campos, Marta and Giocoli, Carlo and Dai, Liang and Struble, Mitchell F. and Treu, Tommaso and Fudamoto, Yoshinobu and Gilman, Daniel and Koekemoer, Anton M. and Lim, Jeremy and Palencia, Jose María and Sun, Fengwu and Windhorst, Rogier A.},
   year={2024},
   month=Sept, pages={A167} }

@article{powerbox, doi = {10.21105/joss.00850}, url = {https://doi.org/10.21105/joss.00850}, year = {2018}, publisher = {The Open Journal}, volume = {3}, number = {28}, pages = {850}, author = {Murray, Steven G.}, title = {powerbox: A Python package for creating structured fields with isotropic power spectra}, journal = {Journal of Open Source Software} }

@ARTICLE{scipy,
  author  = {Virtanen, Pauli and Gommers, Ralf and Oliphant, Travis E. and
            Haberland, Matt and Reddy, Tyler and Cournapeau, David and
            Burovski, Evgeni and Peterson, Pearu and Weckesser, Warren and
            Bright, Jonathan and {van der Walt}, St{\'e}fan J. and
            Brett, Matthew and Wilson, Joshua and Millman, K. Jarrod and
            Mayorov, Nikolay and Nelson, Andrew R. J. and Jones, Eric and
            Kern, Robert and Larson, Eric and Carey, C J and
            Polat, {\.I}lhan and Feng, Yu and Moore, Eric W. and
            {VanderPlas}, Jake and Laxalde, Denis and Perktold, Josef and
            Cimrman, Robert and Henriksen, Ian and Quintero, E. A. and
            Harris, Charles R. and Archibald, Anne M. and
            Ribeiro, Ant{\^o}nio H. and Pedregosa, Fabian and
            {van Mulbregt}, Paul and {SciPy 1.0 Contributors}},
  title   = {{{SciPy} 1.0: Fundamental Algorithms for Scientific
            Computing in Python}},
  journal = {Nature Methods},
  year    = {2020},
  volume  = {17},
  pages   = {261--272},
  adsurl  = {https://rdcu.be/b08Wh},
  doi     = {10.1038/s41592-019-0686-2},
}
\bibliographystyle{aasjournalv7}



\end{document}